\documentclass[submission, Phys]{SciPost}

\usepackage[utf8]{inputenc} 
\usepackage[T1]{fontenc} 	
\usepackage[english]{babel} 

\usepackage[bitstream-charter]{mathdesign}
\usepackage{geometry} 		
\usepackage{amsmath} 		
\usepackage{mathtools} 		
\usepackage{float} 			
\usepackage{graphicx} 		
\usepackage{tabularx} 		
\usepackage{booktabs} 		
\usepackage{color, xcolor} 	
\usepackage{pdfpages} 		
\usepackage{extarrows} 		
\usepackage{multirow} 		
\usepackage{multicol} 		
\usepackage{enumitem} 		
\usepackage{xspace} 		
\usepackage{stackrel} 		
\usepackage{tikz} 			
\usetikzlibrary{positioning,arrows.meta,calc}
\usepackage{braket} 		
\usepackage{bm} 			
\usepackage{tensor} 		
\usepackage{slashed} 		
\usepackage{siunitx} 		
\usepackage{lastpage} 		
\usepackage{cite} 			
\usepackage[normalem]{ulem} 
\usepackage{fontawesome} 	
\usepackage{tocloft} 		
\usepackage{titlesec} 		
\usepackage{doi} 			
\usepackage{hyperref} 		
\usepackage[most]{tcolorbox} 					
\usepackage[nameinlink, capitalize]{cleveref} 	
\usepackage[nottoc, notlot, notlof]{tocbibind} 	
\usepackage[ruled, vlined]{algorithm2e} 		
\usepackage{dsfont}             
\usepackage{makecell}
\usepackage[makeroom]{cancel}
\usepackage{feynmf}

\makeatletter
\def\BState{\State\hskip-\ALG@thistlm}
\makeatother

\makeatletter
\@ifundefined{pdfoutput}{}{\DeclareGraphicsRule{*}{mps}{*}{}}
\makeatother

\makeatletter
\DeclareRobustCommand*{\bfseries}{%
   \not@math@alphabet\bfseries\mathbf
   \fontseries\bfdefault\selectfont
   \boldmath
}
\makeatother

\hypersetup{
	pdftitle={CoCoA},
	pdfauthor={Elmer, Winterhalder},
	colorlinks=true, 			
	linkcolor={red!50!black}, 	
	citecolor={blue!50!black}, 	
	urlcolor={blue!80!black} 	
} 

\DeclareSymbolFont{usualmathcal}{OMS}{cmsy}{m}{n}
\DeclareSymbolFontAlphabet{\mathcal}{usualmathcal}

\SetArgSty{textnormal}
\SetKwComment{Comment}{{\small\#}~}{}
\SetCommentSty{mycommfont}

\setitemize{itemsep=0pt, parsep=0pt} 				
\setenumerate{itemsep=0pt, parsep=0pt} 				
\setitemize{itemsep=2pt,topsep=2pt,parsep=0pt,partopsep=0pt,leftmargin=*}
\setenumerate{itemsep=0pt,topsep=2pt,parsep=0pt,partopsep=0pt,labelindent=3pt,leftmargin=*}
\usepackage{amsmath}
 
\usepackage{amsthm} 		
\theoremstyle{definition}

\newlist{todolist}{itemize}{2}
\setlist[todolist]{label=$\square$}
\usepackage{pifont}
\definecolor{red_cb}{HTML}{e41a1c}
\definecolor{blue_cb}{HTML}{377eb8}
\definecolor{green_cb}{HTML}{4daf4a}
\definecolor{purple_cb}{HTML}{984ea3}
\definecolor{orange_cb}{HTML}{ff7f00}

\definecolor{EmeraldGreen}{HTML}{1ea78d}
\definecolor{EnglishRed}{HTML}{b02427}
\hypersetup{colorlinks=true,urlcolor=EmeraldGreen,citecolor=EmeraldGreen,linkcolor=EnglishRed}

\newcommand{\eqcomma}{\;\text{,}} 	
\newcommand{\eqperiod}{\;\text{.}} 	

\newcommand{\mwith}{\text{with}}

\def\d{\mathrm{d}}

\newcommand\one{\leavevmode\hbox{\small1\normalsize\kern-.33em1}}
\newcommand{\order}{\mathcal{O}} 			

\newcommand{\loss}{\mathcal{L}} 	
\newcommand{\normal}{\mathcal{N}} 	

\newcommand{\arXiv}[2][]{%
	\ifthenelse{\equal{#1}{}}%
	{\href{http://arxiv.org/abs/#2}{arXiv:#2}}%
	{\href{http://arxiv.org/abs/#2}{arXiv:#2~[#1]}}}

\def\slashchar#1{\setbox0=\hbox{$#1$}           
   \dimen0=\wd0                                 
   \setbox1=\hbox{/} \dimen1=\wd1               
   \ifdim\dimen0>\dimen1                        
      \rlap{\hbox to \dimen0{\hfil/\hfil}}      
      #1                                        
   \else                                        
      \rlap{\hbox to \dimen1{\hfil$#1$\hfil}}   
      /                                         
   \fi}

\newcommand{\tikznode}[2]{%
\ifmmode%
\tikz[remember picture,baseline=(#1.base),inner sep=0pt] \node (#1) {$#2$};%
\else
\tikz[remember picture,baseline=(#1.base),inner sep=0pt] \node (#1) {#2};%
\fi}

\def\mathswitchr#1{\relax\ifmmode{\mathrm{#1}}\else$\mathrm{#1}$\xspace\fi}
\def\mathswitch#1{\relax\ifmmode#1\else$#1$\xspace\fi}

\newcommand{\Pg}{\mathswitchr g}

\graphicspath{{./figs/}}

\begin{document}

\begin{center}
{\Large \textbf{\color{scipostdeepblue}
Calibrated Observables from Correlated Amplitude Surrogates
}}
\end{center}

\begin{center}
Nina Elmer\textsuperscript{1}
and Ramon Winterhalder\textsuperscript{2}
\end{center}

\begin{center}
{\bf 1} DAMTP, University of Cambridge, Cambridge, United Kingdom\\
{\bf 2} TIFLab, Universit\`a degli Studi di Milano \& INFN Sezione di Milano, Italy
\end{center}

\begin{center}
\today
\end{center}


\section*{\color{scipostdeepblue}{Abstract}}
{\bf
We propagate the error of neural amplitude surrogates to observables computed from generated events.
For exact training amplitudes, this error is a smooth function over phase space and does not average out in histogram bins or unbinned likelihoods.
We learn it from the residuals of the trained surrogate, correct the prediction for its long-range part, and describe its local correlations with a kernel in phase space.
Observables evaluated on sampled replicas of the surrogate then include these correlations.
For loop-induced $\Pg\Pg \to \gamma\gamma\Pg$ amplitudes, a correlated training loss and this correction reduce the median relative error by a factor of 50 compared with the heteroscedastic loss.
The replicas give calibrated pointwise uncertainties and nominal $68\%$ coverage for histogram bins and sums of up to $10^3$ events.
}

\noindent\rule{\textwidth}{1pt}
\tableofcontents\thispagestyle{fancy}
\noindent\rule{\textwidth}{1pt}
\vspace{10pt}

\clearpage
\section{Introduction}
\label{sec:intro}

Scattering amplitudes are at the heart of precision predictions for the LHC.
Since these predictions also require large event samples, the amplitudes have to be evaluated at millions of phase-space points.
For loop-induced processes, these evaluations can dominate the computational cost of event generation.
Neural surrogates learn these amplitudes from a finite set of reference evaluations~\cite{Bishara:2019iwh,Badger:2020uow,Aylett-Bullock:2021hmo,Maitre:2021uaa,Danziger:2021eeg,Badger:2022hwf,Janssen:2023ahv,Maitre:2023dqz,Bahl:2024gyt,Breso:2024jlt,Herrmann:2025nnz,Bahl:2025xvx,Villadamigo:2025our,Beccatini:2025tpk,Bahl:2026jvt,Bahl:2026qaf,DeCrescenzo:2026tsp,Bahl:2026xpz}, for reviews see Refs.~\cite{Butter:2022rso,Plehn:2022ftl}.
Physics-informed inputs~\cite{Maitre:2021uaa,Janssen:2023ahv,Villadamigo:2025our,DeCrescenzo:2026tsp} and equivariant architectures~\cite{Brehmer:2024yqw,Favaro:2025pgz,Petitjean:2025zjf} improve their accuracy, and scaling studies quantify how it improves with the size of the training sample~\cite{Bahl:2026jvt}.
Combined with neural importance sampling, amplitude surrogates reduce the cost of next-to-leading-order predictions~\cite{DeCrescenzo:2026tsp}.

Replacing exact evaluations with a surrogate introduces an approximation error, which can be either corrected with additional exact evaluations~\cite{Danziger:2021eeg,Janssen:2023ahv,Herrmann:2025nnz} or propagated as a calibrated surrogate uncertainty.
Existing approaches estimate uncertainties at individual phase-space points using Bayesian networks~\cite{Bollweg:2019skg,Badger:2022hwf}, ensembles~\cite{repulsive_ensembles_ml,Bahl:2024gyt}, evidential regression~\cite{Bahl:2025xvx}, or conformal prediction~\cite{Dubey:2026cts}, and assess their pointwise calibration~\cite{Bahl:2024gyt,Bahl:2026qaf,Dubey:2026cts}.
What these uncertainties describe depends on whether the training amplitudes contain numerical noise.
For the amplitudes considered here, we neglect it, so the uncertainty of interest is the approximation error of the surrogate, an epistemic uncertainty in the terminology of Ref.~\cite{Haussmann:2026gbi}.
A heteroscedastic width fitted to the residuals of a network then already includes the training-to-training variation measured by an ensemble spread, and adding the two counts part of the approximation error twice.

For applications, the uncertainty must describe the observables constructed from these predictions.
A cross section, a histogram bin, or an unbinned likelihood combines contributions from many phase-space points, and its uncertainty depends on the correlations between surrogate errors at different points, which pointwise calibration does not determine.
For exact training amplitudes, the residual of a trained network is one fixed function over phase space.
The amplitude and the network are both smooth functions of the phase-space point, so the residual is smooth as well, and nearby points have similar residuals.
While independent errors average down in an observable, the errors of nearby points can add coherently.
An uncertainty model of a surrogate therefore has to describe smooth functions over phase space.
Neglecting these correlations can underestimate the observable uncertainty, even when the pointwise uncertainties are calibrated.
Such correlated error models are standard for deterministic computer models~\cite{Kennedy:2001}, and Gaussian-process and neural-tangent-kernel methods quantify the uncertainties of parton-density determinations~\cite{Candido:2024hjt,Chiefa:2025cap,Elmer:2026sbp}.

In this paper, we learn a correlated model of the residuals of an amplitude surrogate trained with a heteroscedastic loss or a correlated loss that weights residual patterns shared by many points.
Conditioning the long-range part of this model on the training residuals corrects the central prediction.
The remaining width is refitted on held-out training points, and a kernel in physical phase-space coordinates describes the local correlations.
Replicas of this model carry these correlations into every observable.
We evaluate it on the loop-induced $\Pg\Pg\to\gamma\gamma\Pg$ amplitudes of Refs.~\cite{Badger:2022hwf,Bahl:2024gyt,Bahl:2025xvx}.
Correlated training and conditioning improve the accuracy substantially while keeping the pointwise uncertainties calibrated.
For sums over neighbouring points, the local correlations are essential, and their fitted lengths reveal which symmetries the network has learned.

Section~\ref{sec:dataset} introduces the process and the dataset.
Section~\ref{sec:uncertainties} discusses the uncertainty of surrogates trained on exact amplitudes and motivates a covariance model with collective and local components.
Section~\ref{sec:method} introduces the four steps of the method and the propagation with replicas.
We present the results in Sec.~\ref{sec:results} and conclude in Sec.~\ref{sec:conclusion}.

\clearpage
\section{Physics process and dataset}
\label{sec:dataset}

We study the loop-induced partonic process
\begin{align}
  \Pg\Pg \to \gamma\gamma\Pg \eqperiod
  \label{eq:process}
\end{align}
At each phase-space point $x$, the regression target $A(x)$ is the squared one-loop matrix element, averaged over the helicities and colours of the incoming gluons and summed over those of the outgoing particles.
To be concise, we refer to it as the amplitude.

We use the events of Refs.~\cite{Badger:2022hwf,Bahl:2024gyt,Bahl:2025xvx}, generated with \texttt{Sherpa}~\cite{Sherpa:2019gpd} for a collider energy of $\sqrt{s} = 1$~TeV.
The squared matrix elements are evaluated with \texttt{NJet}~\cite{Badger:2012pg}.
The events satisfy
\begin{align}
  p_{T,j} &> 20~\mathrm{GeV} \eqcomma &
  |\eta_j| &< 5 \eqcomma &
  \Delta R_{j\gamma},\,\Delta R_{\gamma\gamma} &> 0.4 \eqcomma \notag\\
  p_{T,\gamma_1} &> 40~\mathrm{GeV} \eqcomma &
  p_{T,\gamma_2} &> 30~\mathrm{GeV} \eqcomma &
  |\eta_\gamma| &< 2.37 \eqperiod
  \label{eq:cuts}
\end{align}
Here the jet $j$ is the final-state gluon, $\gamma_1$ and $\gamma_2$ are ordered by decreasing transverse momentum, and the jet--photon separation cut applies to both photons.
The cuts follow Ref.~\cite{Aylett-Bullock:2021hmo}.
The cut on $p_{T,j}$ keeps the gluon away from the soft and collinear regions, where the amplitude diverges, and the remaining cuts correspond to typical experimental acceptance and isolation requirements.

The sample contains 1.1 million events, split into $70\%$ for training, $10\%$ for validation, and $20\%$ for testing.
The network inputs are the 20 four-momentum components of the five external particles in the laboratory frame and the logarithms of their ten pairwise Minkowski products, standardised with the training statistics.
The networks are trained on the standardised log-amplitude
\begin{align}
  \ell(x) = \frac{\log A(x) - \mu_\text{train}}{s_\text{train}} \eqcomma
  \label{eq:preprocessing}
\end{align}
where $\mu_\text{train}$ and $s_\text{train}$ are the mean and the standard deviation of $\log A$ over the training points.

\section{Learned uncertainties for exact training amplitudes}
\label{sec:uncertainties}

We first discuss what a learned width describes when the training amplitudes are exact, and then how the error of the surrogate enters observables.
The arguments apply to scalar regression in general.
Here, we use the amplitude $A(x)$ as the target and turn to the preprocessed log-amplitude $\ell(x)$ in Sec.~\ref{sec:log_space}.
A network carries its weights as a subscript, as in $\sigma_\theta(x)$, and every function of the phase-space point carries its argument $x$.
At the points $x_i$ of a sample, we abbreviate $f_i = f(x_i)$ and drop the network weights.
Averages are written as $\langle \cdot \rangle$, with a subscript that says over what they average.

\subsection{Heteroscedastic widths and ensembles}
\label{sec:predictive}

A heteroscedastic network with weights $\theta$ predicts a mean $\overline{A}_\theta(x)$ and a width $\sigma_\theta(x)$ at every phase-space point.
It is trained on the amplitudes $A_\text{train}(x)$ with the Gaussian negative log-likelihood
\begin{align}
  \loss_\text{het} = \left\langle \frac{\big[ A_\text{train}(x) - \overline{A}_\theta(x) \big]^2}{2 \sigma_\theta^2(x)} + \log \sigma_\theta(x) \right\rangle_{x \sim D_\text{train}} \eqperiod
  \label{eq:het_loss}
\end{align}
An ensemble of $N_\text{ens}$ independently trained networks with weights $\theta_k$ quotes the mean prediction and combines the widths and the spread of its members~\cite{Bahl:2024gyt,Bahl:2025xvx},
\begin{align}
  A_\text{NN}(x) &= \frac{1}{N_\text{ens}} \sum_{k=1}^{N_\text{ens}} \overline{A}_{\theta_k}(x) \eqcomma \notag \\
  \sigma_\text{tot}^2(x)
  &= \frac{1}{N_\text{ens}} \sum_{k=1}^{N_\text{ens}} \sigma_{\theta_k}^2(x)
   + \frac{1}{N_\text{ens}} \sum_{k=1}^{N_\text{ens}} \big[ \overline{A}_{\theta_k}(x) - A_\text{NN}(x) \big]^2
   \equiv \sigma_\text{syst}^2(x) + \sigma_\text{stat}^2(x) \eqperiod
  \label{eq:sigma_tot}
\end{align}
The two terms are called systematic and statistical uncertainty in Refs.~\cite{Bahl:2024gyt,Bahl:2025xvx}, and \cref{eq:sigma_tot} is the law of total variance for the equally weighted mixture of the predictive distributions of the members.
To see what the two terms describe, we split the error of member $k$ into
\begin{align}
  A_\text{true}(x) - \overline{A}_{\theta_k}(x) &= b(x) + \delta_k(x) \notag\\[0.5em]
  \mwith
  \qquad
    \big\langle \delta_k(x) \big\rangle_\theta &= 0 \eqcomma
  \qquad
  \big\langle \delta_k(x) \, \delta_{k'}(x) \big\rangle_\theta = \delta_{kk'} \, \sigma_\text{stat}^2(x) \eqcomma
  \label{eq:bias_fluctuation}
\end{align}
where $\langle \cdot \rangle_\theta$ averages over the weights of independent trainings on the same training sample.
The bias $b(x)$ is shared by all these trainings and comes from the limited expressivity of the network, regions with few training points, and the inductive bias of architecture and optimiser.
The fluctuation $\delta_k(x)$ varies between trainings through initialisation and stochastic optimisation, and the member spread in \cref{eq:sigma_tot} estimates its variance.
Both parts are epistemic in the taxonomy of Ref.~\cite{Haussmann:2026gbi}.
We denote the local size of the bias by
\begin{align}
  \sigma_\text{bias}^2(x) = \big\langle b^2(x) \big\rangle_\text{loc} \eqcomma
  \label{eq:sigma_bias}
\end{align}
where $\langle \cdot \rangle_\text{loc}$ averages over the neighbourhood of $x$.
Numerical noise in the training amplitudes,
\begin{align}
  A_\text{train}(x) = A_\text{true}(x) + \varepsilon(x)
  \qquad \text{with} \qquad
  \big\langle \varepsilon^2(x) \big\rangle_\text{loc} = \sigma_\text{train}^2(x) \eqcomma
  \label{eq:label_noise}
\end{align}
is the only aleatoric contribution we consider.
For a flexible width network, the heteroscedastic loss is minimised by the local mean squared residual of its own member.
Averaged over trainings, the learned width is
\begin{align}
  \sigma_\text{syst}^2(x) = \sigma_\text{train}^2(x) + \sigma_\text{bias}^2(x) + \sigma_\text{stat}^2(x) \eqcomma
  \label{eq:syst_decomposition}
\end{align}
so it contains the noise and the full error of its member, including the fluctuation that the member spread describes.
The ensemble mean has the smaller error
\begin{align}
  \Big\langle \big[ A_\text{true}(x) - A_\text{NN}(x) \big]^2 \Big\rangle_{\theta,\text{loc}}
  = \sigma_\text{bias}^2(x) + \frac{\sigma_\text{stat}^2(x)}{N_\text{ens}} \eqcomma
  \label{eq:mse_of_mean}
\end{align}
because averaging reduces the fluctuation and leaves the shared bias.
For noisy training amplitudes, $\sigma_\text{train}$ dominates, and the sum of \cref{eq:sigma_tot} approximates the error of the mean with respect to a new noisy amplitude.
For exact training amplitudes, $\sigma_\text{train} = 0$, and the sum becomes
\begin{align}
  \sigma_\text{tot}^2(x) = \sigma_\text{bias}^2(x) + 2 \sigma_\text{stat}^2(x) \eqcomma
  \label{eq:sum_rule_exact}
\end{align}
which counts the fluctuation twice and exceeds the error of the mean.

This explains two observations in our earlier work on noise-free amplitudes.
The averaged member widths of Ref.~\cite{Bahl:2025xvx} overestimated the error of the ensemble mean, which was traced to the width absorbing part of the fluctuation.
According to \cref{eq:syst_decomposition}, a flexible width absorbs all of it.
In Ref.~\cite{Bahl:2024gyt}, the same effect made the systematic pulls of ensembles under-confident, and the widths were rescaled globally.

Ensemble members or samples of Bayesian network weights are smooth functions of phase space, and sampling them propagates the uncertainty to event weights and distributions~\cite{Bellagente:2021yyh}.
For exact amplitudes, however, such samples only describe the fluctuation $\delta_k$.
The error of the mean prediction also contains the shared bias $b$, which no sample describes and which limits the accuracy of large ensembles~\cite{Bahl:2025xvx}.
While Refs.~\cite{Bahl:2024gyt,Bahl:2025xvx} combine the uncertainties of the members, we keep the trained surrogate fixed and learn its error from its residuals $A_\text{train}(x) - A_\text{NN}(x)$, as described in Sec.~\ref{sec:method}.
On points the surrogate was not trained on, these residuals have the mean square of \cref{eq:mse_of_mean}, plus $\sigma_\text{train}^2$ for noisy amplitudes, for any surrogate and any $N_\text{ens}$.
Residuals on its own training points underestimate this error, because the network has adapted to them.

\subsection{From amplitudes to observables}
\label{sec:correlations}

In a Monte Carlo estimate, observables are sums over phase-space points.
For a linear observable
\begin{align}
  T = \sum_i c_i A(x_i)
  \label{eq:linear_observable}
\end{align}
with weights $c_i$ that do not depend on the amplitude, the error of the surrogate prediction is
\begin{align}
  T_\text{true} - T_\text{NN} = \sum_i c_i \big[ b(x_i) + \overline{\delta}(x_i) \big] \eqcomma 
  \qquad
  \overline{\delta}(x_i) = \frac{1}{N_\text{ens}} \sum_{k=1}^{N_\text{ens}} \delta_k(x_i) \eqperiod
  \label{eq:observable_error}
\end{align}
The weights contain everything except the amplitude, including parton densities, phase-space factors, and bin information, as discussed in Sec.~\ref{sec:propagation}.
We model the unknown error function probabilistically. 
Its variance under this model involves the covariance of errors at different phase-space points,
\begin{align}
  \text{Var} \big( T_\text{true} - T_\text{NN} \big) = \sum_{i,j} c_i c_j \, \Sigma_{ij} \eqcomma
  \quad
  \Sigma_{ij} = \text{Cov} \big( A_\text{true}(x_i) - A_\text{NN}(x_i), A_\text{true}(x_j) - A_\text{NN}(x_j) \big) \eqperiod
  \label{eq:observable_variance}
\end{align}
For comparable positive contributions with independent errors, the relative uncertainty of a sum of $n$ points decreases like $1/\sqrt{n}$. 
Positively correlated errors can add coherently, so retaining only the diagonal entries $\Sigma_{ii}$ can underestimate the uncertainty of large sums. 
The effect depends on the observable weights and the covariance.

The amplitude is a smooth function of the phase-space point, and the surrogate is one by construction.
Their difference, the prediction error $b + \overline{\delta}$, is therefore also a smooth function of $x$, and for exact training amplitudes it is the whole error.
For one trained surrogate, it is one fixed function, and in our probabilistic model one draw from a Gaussian process over phase space. 
Every such draw, and with it every surrogate the uncertainty model allows, must again be a smooth function.
Independent errors at every point, as in the usual propagation of pointwise uncertainties, describe the noise of independent measurements.
For a surrogate, they only describe numerical noise in the training amplitudes, which adds a diagonal term $\sigma_\text{train}^2(x_i) \, \delta_{ij}$ to the covariance of the errors with respect to new amplitudes.

We model the covariance $\Sigma_{ij}$ of \cref{eq:observable_variance} with a long-range and a local component.
Error structure shared by many points, for instance a slight offset over a large region of phase space, is correlated over large distances.
We call this component collective and describe it by a small number of functions $F_a(x)$.
In addition, the network interpolates between the training points, and the remaining error can vary on shorter scales.
We describe its local correlations by a kernel $K(x,x')$ with $K(x,x)=1$, which decays over a characteristic distance $\xi$.
Together,
\begin{align}
  \Sigma_{ij} &= \sum_a F_{ia} F_{ja} + \sqrt{D_i} \, K_{ij} \sqrt{D_j} \notag \\
  \mwith
  \qquad
  F_{ia} &= F_a(x_i) \eqcomma
  \quad
  D_i = D(x_i) \eqcomma
  \quad
  K_{ij} = K(x_i,x_j) \eqcomma
  \label{eq:two_scales}
\end{align}
where $D(x)$ is the part of the local variance not described by the collective part.
The variance of a linear observable becomes
\begin{align}
  \text{Var} \big( T_\text{true} - T_\text{NN} \big)
  = \sum_a \Big( \sum_i c_i F_{ia} \Big)^2 + \sum_{i,j} c_i c_j \sqrt{D_i} \, K_{ij} \sqrt{D_j} \eqperiod
  \label{eq:two_scales_observable}
\end{align}
For a sum with unit weights over $n$ points with similar widths in one region of phase space, the two parts scale differently,
\begin{align}
  \text{Var} \big( T_\text{true} - T_\text{NN} \big)
  \approx n^2 \sum_a \big\langle F_a \big\rangle_\text{sum}^2 + n \, \big\langle D \big\rangle_\text{sum} \big( 1 + n_\xi \big)
  \qquad \text{with} \qquad
  n_\xi = \sum_{j \neq i} K_{ij} \eqcomma
  \label{eq:two_scales_sum}
\end{align}
where $\langle \cdot \rangle_\text{sum}$ averages over the summed points, and $n_\xi$ counts the other points within a correlation length of a given point. 
A collective component with a nonzero projection onto the sum can dominate at large $n$.
We learn both components from the training residuals and condition the collective part on them, which turns it into a correction of the prediction and leaves only the remaining error as uncertainty. 
The local part matters once $n_\xi$ is not small, and $n_\xi$ grows linearly with the number of points in a given region. 
A sparse test sample can have limited sensitivity to local correlations, while much denser samples generated with the surrogate can contain many points within a correlation length.

Correlations also matter for unbinned analyses, which evaluate the event density at every event.
For $N$ events and a model parameter $\alpha$, the log-likelihood is
\begin{align}
  \log L(\alpha) = \sum_{i=1}^{N} \log \frac{A(x_i;\alpha)}{\sigma_\text{fid}(\alpha)} + \text{const} \eqcomma
  \qquad
  \sigma_\text{fid}(\alpha) = \int \d\Phi_\text{had}(x) \; A(x;\alpha) \eqcomma
  \label{eq:unbinned_likelihood}
\end{align}
where the hadronic phase-space measure $\d\Phi_\text{had}(x)$ contains the parton densities, the flux and symmetry factors and the cuts.
The surrogate error enters through the sum over the $N$ events and through the fiducial cross section, which is itself an integral of the amplitude over phase space.
To first order, the shift of a fitted parameter is a linear observable of the log-amplitude errors, weighted with the score of every event,
\begin{align}
  \partial_\alpha \log \frac{A(x_i;\alpha)}{\sigma_\text{fid}(\alpha)} \eqcomma
  \label{eq:score}
\end{align}
whose average over the events vanishes.
A constant offset of $\log A$ cancels against the normalisation, but a collective error with a nonzero projection onto the score does not average out with $N$, and local correlations limit the gain from a higher event density.
For independent errors the shift decreases like $1/\sqrt{N}$, so an uncorrelated error model can underestimate the surrogate uncertainty of unbinned fits.
We leave a quantitative study of unbinned likelihoods to future work.

The fixed error function also limits what a coverage test can see.
All bins and event subsets evaluated with one surrogate share this function, so their coverage fractions need not be independent, and large sums can probe similar projections of it.
Independent trainings redraw the fluctuation and provide additional error realisations, while the bias remains common to all of them.

\subsection{Log-amplitude and amplitude space}
\label{sec:log_space}

The networks are trained on the preprocessed amplitudes $\ell(x)$ of \cref{eq:preprocessing}, and the preceding error decomposition applies to this regression target.
We write $\ell_\text{NN}(x)$ and $\sigma_\ell(x)$ for the prediction and its uncertainty.
For a Gaussian uncertainty in $\ell$-space, the amplitude follows a log-normal distribution with the dimensionless width $w(x) = s_\text{train} \sigma_\ell(x)$.
With the naive re-transformation 
\begin{align}
    A_0(x) = \exp \big( s_\text{train} \ell_\text{NN}(x) + \mu_\text{train} \big)\eqcomma
\end{align}
its median is $A_0(x)$, while its mean and variance are
\begin{align}
  A_\text{NN}(x) = A_0(x) \, e^{w^2(x)/2} \eqcomma
  \qquad
  \sigma_A^2(x) = A_\text{NN}^2(x) \left[ e^{w^2(x)} - 1 \right] \approx w^2(x) A_\text{NN}^2(x) \eqperiod
  \label{eq:lognormal_moments}
\end{align}
For the widths in this paper, $w\ll1$ for almost all points, and the mean and median agree up to a relative correction of order $w^2$. 
The pulls in the two spaces are defined as
\begin{align}
  t_\ell(x) = \frac{\ell_\text{true}(x) - \ell_\text{NN}(x)}{\sigma_\ell(x)} \eqcomma
  \qquad
  t_A(x) = \frac{A_\text{true}(x) - A_\text{NN}(x)}{\sigma_A(x)} \eqperiod
  \label{eq:pulls}
\end{align}
For a calibrated Gaussian model in log-amplitude space, $t_\ell \sim \normal(0,1)$.
Inserting $A_\text{true} = A_0 \, e^{w t_\ell}$ into the amplitude pull leads to
\begin{align}
  t_A = \frac{e^{w t_\ell - w^2/2} - 1}{\sqrt{e^{w^2} - 1}} = t_\ell + \frac{w}{2} \left( t_\ell^2 - 1 \right) + \order(w^2) \eqcomma
  \label{eq:tA}
\end{align}
which has zero mean and unit variance but is skewed by order $w$, even for a perfectly calibrated uncertainty. 
Quantile intervals transform under the monotonic map from $\ell$ to $A$ without changing their coverage. 
Per-point coverage is therefore identical for an interval in log-amplitude space and its transformed amplitude interval, while the pulls can differ in the tails.
This does not hold for intervals constructed as a mean plus or minus a standard deviation in each space.
For observables, the transformation matters because sums are formed in amplitude space. 
We therefore sample in $\ell$-space and transform every replica to amplitudes exactly, as described in Sec.~\ref{sec:propagation}.

\clearpage
\section{Learning the error of a trained surrogate}
\label{sec:method}

Following Sec.~\ref{sec:uncertainties}, we separate the training of the surrogate from the modelling of its uncertainty.
A network trained with any loss provides the central prediction $\ell_\text{NN}(x)$, and the uncertainties learned jointly with it are discarded.
We then keep the trained surrogate fixed and learn its error from its own training residuals, as a function of phase space with the collective and local components of \cref{eq:two_scales}.
Learning a width on the residuals of the ensemble prediction was proposed in Ref.~\cite{Bahl:2025xvx}, separating the training of mean and width is motivated in Refs.~\cite{seitzer2022pitfalls,yi2025cooperativebayesianvariancenetworks}, and recalibrating the uncertainty of a trained network after the fact is discussed in Ref.~\cite{kuleshov2018calibrated}.
Describing the error of a model with a Gaussian process and conditioning it on known residuals is the idea behind model-discrepancy terms in the calibration of computer models~\cite{Kennedy:2001} and regression kriging~\cite{Cressie:1993}.

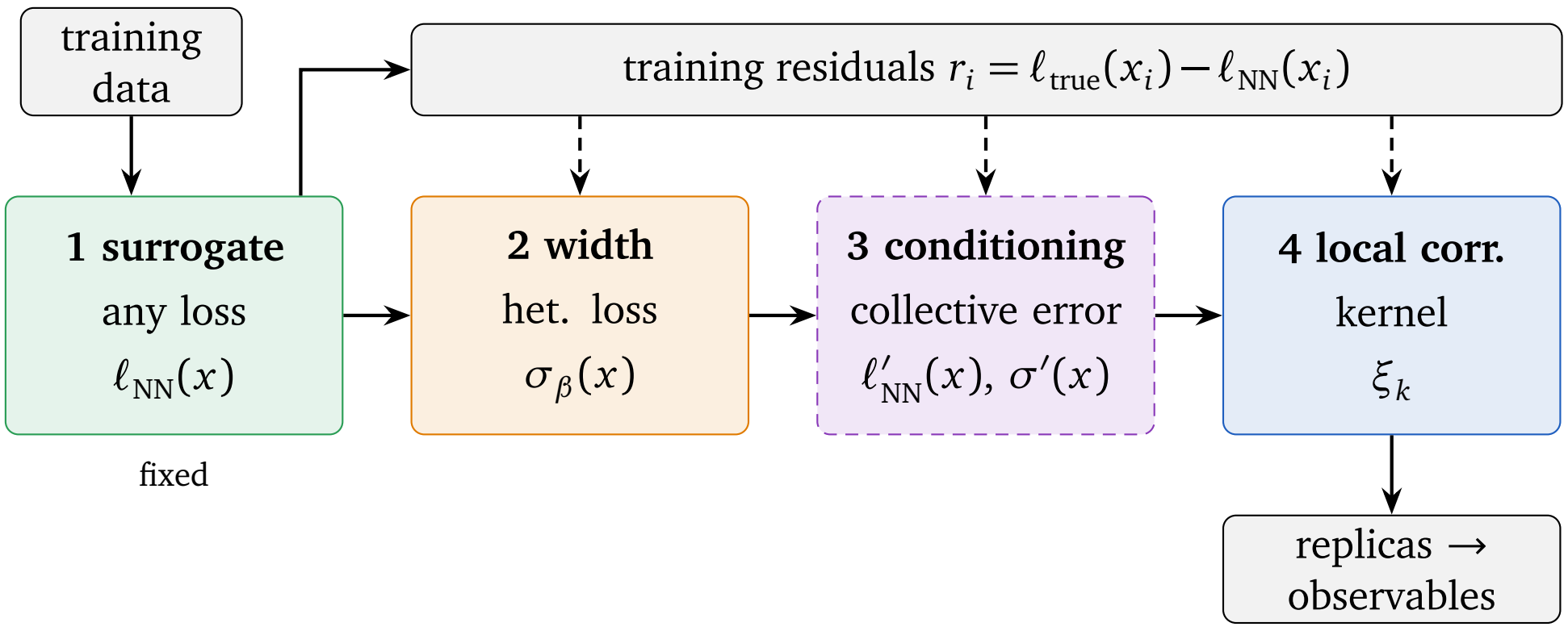
\begin{figure}[b!]
  \centering
\begin{tikzpicture}[
  font=\small,
  box/.style={draw, rounded corners=3pt, align=center, minimum height=1.95cm, text width=2.55cm, inner sep=3pt},
  data/.style={draw, rounded corners=3pt, align=center, minimum height=0.75cm, inner sep=3pt, fill=black!5},
  arr/.style={-{Stealth[length=2.2mm]}, thick},
  lab/.style={font=\scriptsize, align=center},
  node distance=0.55cm
]
  \definecolor{cpred}{HTML}{2A9D55}
  \definecolor{csig}{HTML}{E07B00}
  \definecolor{ccond}{HTML}{8A3AB9}
  \definecolor{cloc}{HTML}{1F5FBF}

  \node[box, fill=cpred!12, draw=cpred] (s1) {\textbf{1 surrogate}\\[3pt] any loss\\[3pt] $\ell_\text{NN}(x)$};
  \node[box, fill=csig!12, draw=csig, right=of s1] (s2) {\textbf{2 width}\\[3pt] het. loss\\[3pt] $\sigma_\beta(x)$};
  \node[box, fill=ccond!12, draw=ccond, densely dashed, right=of s2] (s3) {\textbf{3 conditioning}\\[3pt] collective error\\[3pt] $\ell'_\text{NN}(x)$, $\sigma'(x)$};
  \node[box, fill=cloc!12, draw=cloc, right=of s3] (s4) {\textbf{4 local corr.}\\[3pt] kernel\\[3pt] $\xi_k$};

  \node[data, above=0.65cm of s1, text width=1.6cm, xshift=-0.35cm] (train) {training\\ data};
  \path let \p1 = ($(s4.north east) - (s2.north west)$) in
    node[data, minimum width=\x1, anchor=south west] (res) at ($(s2.north west) + (0, 0.65)$)
      {training residuals $r_i = \ell_\text{true}(x_i) - \ell_\text{NN}(x_i)$};
  \node[data, below=0.65cm of s4, text width=2.55cm] (rep) {replicas $\to$ observables};

  \draw[arr] (train) -- (train |- s1.north);
  \draw[arr] (s1) -- (s2);
  \draw[arr] (s2) -- (s3);
  \draw[arr] (s3) -- (s4);
  \draw[arr] (s4) -- (rep);
  \draw[arr] ($(s1.north east) + (-0.35, 0)$) |- (res.west);
  \foreach \s in {s2, s3, s4}
    \draw[arr, densely dashed] (res.south -| \s) -- (\s.north);

  \node[lab, below=0.08cm of s1] {fixed};
\end{tikzpicture}
  \caption{The four steps of the method.
  The trained surrogate stays fixed, and steps~2 to~4 learn its error from the training residuals. 
  Correlation fitting, analytic conditioning, and width refitting are grouped within step~3.}
  \label{fig:pipeline}
\end{figure}

\begin{figure}[t!]
  \centering
  \includegraphics{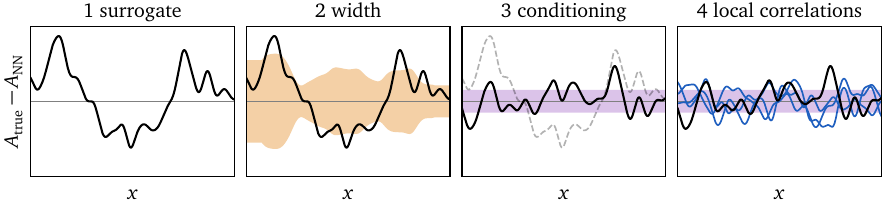}
  \caption{Schematic of the error of a surrogate, as described after each step.
  The width gives its size, but not its shape.
  The conditioning removes the collective part and leaves a local part with a short correlation length.
  Replicas drawn with the kernel of step~4 are smooth functions like this local error.}
  \label{fig:schematic}
\end{figure}

The method has four steps, summarised in Fig.~\ref{fig:pipeline} and illustrated in Fig.~\ref{fig:schematic}.
\begin{enumerate}
\item \textit{Surrogate}
A network trained with any loss provides the prediction $\ell_\text{NN}(x)$.
\item \textit{Width}
A second network learns the width $\sigma_\beta(x)$ from the residuals of the trained surrogate.
\item \textit{Conditioning}
A correlation network learns the shape of the collective error, its amplitude is conditioned on the training residuals, and the width is refitted on the corrected residuals.
\item \textit{Local correlations}
A kernel describes how the remaining error is correlated between nearby phase-space points, so that replicas of the surrogate become smooth functions of phase space.
\end{enumerate}
In Sec.~\ref{sec:results}, we compare the surrogate after all four steps with the heteroscedastic and correlated surrogates and their uncertainties as trained.

Since residuals on its own training points underestimate the error of a network, we train the surrogate, the initial width network and the correlation network, and evaluate the conditioning, on $80\%$ of the training points.
The width refit in step~3 and the kernel fit in step~4 use the remaining $20\%$, whose residuals have entered neither the training of the surrogate nor the conditioning.
The validation points only select training epochs and correlation-network restarts, and the test points are reserved for evaluation.
In the fitting and conditioning equations below, $D_\text{train}$ denotes the training points used for the respective step, and $N_\text{train}$ their number.

\subsection{Step 1: surrogate}
\label{sec:losses}

The surrogate is trained either with the heteroscedastic loss or with a correlated loss.
The heteroscedastic loss lets the network predict a mean $\overline{\ell}_\theta(x)$ and a width $\sigma_\theta(x)$ at every phase-space point,
\begin{align}
  \loss_\text{het} = \left\langle \frac{\big[ \ell_\text{true}(x) - \overline{\ell}_\theta(x) \big]^2}{2 \sigma_\theta^2(x)} + \log \sigma_\theta(x) \right\rangle_{x \sim D_\text{train}} \eqperiod
  \label{eq:het_loss_ell}
\end{align}
Points that are hard to fit get a large width and therefore a small weight, and the network focuses its training capacity on regions with possible improvement.
This weighting has improved amplitude-surrogate accuracy relative to the MSE loss in earlier studies~\cite{Bahl:2024gyt,Bahl:2025xvx}.
The correlated loss extends this weighting from points to patterns of errors over phase space~\cite{monteiro:2020}.
It describes the errors of all points in a batch together, with a limited number $R$ of collective directions, namely the rank.
For every point $x_i$, the network predicts, in addition to $\overline{\ell}_\theta(x_i)$ and $\sigma_\theta(x_i)$, how strongly its error takes part in the collective directions, $0 \le \rho_\theta(x_i) < 1$, and in which direction, given by a unit vector with components $u_{\theta,a}(x_i)$ and $a = 1, \dots, R$.
The covariance of the errors of two points in a batch is
\begin{align}
  \Sigma_{ij} = \delta_{ij} D_i + \sum_{a=1}^{R} F_{ia} F_{ja}
  \qquad \text{with} \qquad
  F_{ia} = \sigma_i \rho_i u_{ia}
  \quad \text{and} \quad
  D_i = \sigma_i^2 \left( 1 - \rho_i^2 \right) \eqperiod
  \label{eq:lowrank_cov}
\end{align}
This is the covariance described by \cref{eq:two_scales} for points separated by distances much greater than the correlation length $\xi$, as in a random batch where the local component acts independently.
On the diagonal, the two terms add up to the width, $\Sigma_{ii} = \sigma_i^2$.
For $R = 0$, we recover the heteroscedastic loss.
With the residuals of the network mean,
\begin{align}
  \overline{r}_i = \ell_\text{true}(x_i) - \overline{\ell}_\theta(x_i) \eqcomma
  \label{eq:residuals_training}
\end{align}
the correlated loss is the Gaussian negative log-likelihood of these residuals for a batch of $B$ points,
\begin{align}
  \loss_\text{corr} = \frac{1}{2B} \left(
  \sum_{i,j=1}^{B} \overline{r}_i \big( \Sigma^{-1} \big)_{ij} \overline{r}_j + \log \det \Sigma \right) \eqperiod
  \label{eq:corr_loss}
\end{align}
Because $\Sigma$ is a diagonal matrix plus a matrix of rank $R$, its inverse and determinant follow from the matrix inversion and determinant lemmas.
With the $R \times R$ matrix and the vector
\begin{align}
  M_{ab} = \delta_{ab} + \sum_{i=1}^{B} \frac{F_{ia} F_{ib}}{D_i}
  \qquad \text{and} \qquad
  v_a = \sum_{i=1}^{B} \frac{F_{ia} \overline{r}_i}{D_i} \eqcomma
  \label{eq:capacitance}
\end{align}
the two terms of the correlated loss read
\begin{align}
  \sum_{i,j=1}^{B} \overline{r}_i \big( \Sigma^{-1} \big)_{ij} \overline{r}_j &= \sum_{i=1}^{B} \frac{\overline{r}_i^2}{D_i} - \sum_{a,b=1}^{R} v_a \big( M^{-1} \big)_{ab} v_b \eqcomma \notag \\
  \log \det \Sigma &= \sum_{i=1}^{B} \log D_i + \log \det M \eqperiod
  \label{eq:woodbury}
\end{align}
Only $M_{ab}$ has to be inverted, so the cost grows like $B R^2$ instead of $B^3$.

Holding the covariance fixed, the gradient of the correlated loss with respect to the mean $\overline{\ell}_\theta(x_i)$ is proportional to $-\sum_j (\Sigma^{-1})_{ij} \overline{r}_j$.
The inverse covariance suppresses residual components along the collective directions.
For a residual pattern $\overline{r}_i = \sum_a F_{ia} z_a$ along these directions, the quadratic term of the loss is
\begin{align}
  \sum_{i,j=1}^{B} \overline{r}_i \big( \Sigma^{-1} \big)_{ij} \overline{r}_j
  = \sum_{a=1}^{R} z_a^2 - \sum_{a,b=1}^{R} z_a \big( M^{-1} \big)_{ab} z_b
  < \sum_{a=1}^{R} z_a^2 \eqcomma
  \label{eq:collective_cost}
\end{align}
with $M_{ab}$ from \cref{eq:capacitance}.
This cost is bounded however many points share the pattern, while the heteroscedastic loss charges $\sum_i \overline{r}_i^2 / \sigma_i^2$, which grows with their number.
For a single direction with $\sigma_i = \sigma$, $\rho_i = \rho$ and $u_{i1} = 1$, the pattern is a common shift of the batch, and the ratio of the two costs is
\begin{align}
  \frac{\sum_{i,j} \overline{r}_i \big( \Sigma^{-1} \big)_{ij} \overline{r}_j}{\sum_i \overline{r}_i^2 / \sigma_i^2} = \frac{1}{1 - \rho^2 + B \rho^2} \eqcomma
  \label{eq:offset_ratio}
\end{align}
so for $B = 1024$ and $\rho = 0.1$, the value at initialisation, a common offset of the batch already costs the correlated loss eleven times less than the heteroscedastic loss.
A collective error that is present when the correlations form, such as a global offset, can then stay in the surrogate, which is why we switch on the correlations gradually during its training, as described in App.~\ref{app:training}.
After training, the rank-128 surrogate has a median $\rho_\theta$ of 0.92.
On batches of 1024 test points and for $z_a$ drawn from a standard normal distribution, the ratio of the expected costs is $0.120 \pm 0.002$ over the five trainings of the rank scan, and for a common shift of the batch it is $0.014 \pm 0.002$.
The surrogate therefore fits collective residual patterns only weakly, and the conditioning in step~3 removes them.
A higher rank allows more such patterns, consistent with the gain of the conditioning growing with the rank in Sec.~\ref{sec:results}.

The surrogate is a single MLP or an ensemble of $N_\text{ens}$ independently trained MLPs.
In both cases, the prediction is the average over the members,
\begin{align}
  \ell_\text{NN}(x) = \frac{1}{N_\text{ens}} \sum_{k=1}^{N_\text{ens}} \overline{\ell}_{\theta_k}(x) \eqcomma
  \label{eq:predictor}
\end{align}
with $N_\text{ens} = 1$ for a single MLP.
The ensemble only serves to give a better surrogate, since averaging reduces the statistical part of its mean squared error by a factor $N_\text{ens}$, according to \cref{eq:mse_of_mean}.
We use a single MLP with the inputs described in Sec.~\ref{sec:dataset} and the training settings listed in Tab.~\ref{tab:training_settings}.

\begin{table}[t]
  \centering
  \begin{tabular}{l cc}
    \toprule
    loss & single MLP & ensemble \\
    \midrule
    heteroscedastic & $\sigma_\theta(x)$ & $\sigma_\text{tot}(x)$ \\
    correlated & $\sigma_\theta(x)$, $F_{ia}$ & $\sigma_\text{tot}(x)$, $F_{ia}$ \\
    \bottomrule
  \end{tabular}
  \caption{Uncertainties quoted by the surrogates as trained.
  The width $\sigma_\text{tot}(x)$ of an ensemble combines the widths and the spread of its members, \cref{eq:sigma_tot}.
  The correlated loss adds the collective factors $F_{ia}$ of \cref{eq:lowrank_cov}.}
  \label{tab:uncertainties_trained}
\end{table}

Every surrogate already comes with an uncertainty, summarised in Tab.~\ref{tab:uncertainties_trained}.
With the heteroscedastic loss, each member adds its width, and the ensemble combines the widths and the spread of its members using the sum in \cref{eq:sigma_tot}, as in Refs.~\cite{Bahl:2024gyt,Bahl:2025xvx}.
The correlated loss adds the collective part $F_{ia}$.
We call these the uncertainties as trained and use them only for comparison.
The following steps learn the uncertainty from the residuals of the trained surrogate.

\subsection{Step 2: width}
\label{sec:sigma_head}

We train a width network $\sigma_\beta(x)$ with the heteroscedastic loss of \cref{eq:het_loss_ell}, now with the mean fixed to the trained surrogate,
\begin{align}
  \loss_\sigma = \left\langle \frac{\big[ \ell_\text{true}(x) - \ell_\text{NN}(x) \big]^2}{2 \sigma_\beta^2(x)} + \log \sigma_\beta(x) \right\rangle_{x \sim D_\text{train}} \eqperiod
  \label{eq:sigma_head}
\end{align}
This initial width supplies the fixed marginal scale for fitting the collective correlations.
The quoted width is refitted on the held-out training points in step~3.

\subsection{Step 3: conditioning}
\label{sec:conditioning}

A correlation network with weights $\kappa$ learns which part of the error is shared between points.
It predicts $\rho_\kappa(x)$ and $u_{\kappa,a}(x)$, which give the factors and the independent variance
\begin{align}
  F_a(x) = \sigma_\beta(x) \, \rho_\kappa(x) \, u_{\kappa,a}(x)
  \qquad \text{and} \qquad
  D(x) = \sigma_\beta^2(x) \big[ 1 - \rho_\kappa^2(x) \big]
  \label{eq:corr_factors}
\end{align}
as in \cref{eq:lowrank_cov}.
It is trained with the correlated loss of \cref{eq:corr_loss} on the residuals of the trained surrogate,
\begin{align}
  r_i = \ell_\text{true}(x_i) - \ell_\text{NN}(x_i) \eqcomma
  \label{eq:residuals}
\end{align}
with the width fixed to $\sigma_\beta(x)$ from step~2.
Since the width is fixed, it can only decide which part of the error is collective and which part is not.
The correlation network has rank $R=128$ for all surrogates, including the heteroscedastic one, so that the rank study only varies the rank of the training loss.
At $\rho_\kappa(x) \approx 0$, the gradient for the loadings vanishes, and a correlation network can stay on this plateau.
We therefore train it from three initialisations and keep the one with the best validation loss.
The low-rank covariance describes the residuals as
\begin{align}
  r_i = \sum_{a=1}^{R} F_{ia} z_a + \sqrt{D_i} \, \epsilon_i \eqcomma
  \qquad
  z_a \sim \normal(0,1) \eqcomma
  \qquad
  \epsilon_i \sim \normal(0,1) \eqcomma
  \label{eq:latent_model}
\end{align}
with a latent vector $z_a$ shared by all points.
The Gaussian likelihood marginalises over the latent coefficients $z_a$.
The trained surrogate, however, has one fixed error function, which corresponds to one fixed value of $z_a$.
This is the collective part of the error of Sec.~\ref{sec:correlations}.
Drawing $z_a$ from its prior during propagation would discard the information about this realisation contained in the known residuals.

We estimate the collective error by conditioning on the training residuals.
Once the surrogate, width, and loading functions are fixed, this step is analytic and requires no further numerical optimisation.
The resulting posterior is conditional on these fitted functions and does not include uncertainty in their estimation.
It uses the trained surrogate and the factors $F_{ia}$ and independent variances $D_i$ of \cref{eq:corr_factors}, evaluated on the $N_\text{train}$ training points.
The latent model of \cref{eq:latent_model} combines a rank-$R$ Gaussian-process component with diagonal residual variance~\cite{Rasmussen:2006gp}, and the training residuals are one draw from it, with one unknown latent vector $z_a$.
For a given $z_a$, the residuals are independent Gaussians, and the prior of $z_a$ is a standard normal,
\begin{align}
  p(r|z) = \prod_{i \in D_\text{train}} \normal \Big( r_i \Big| \sum_{a=1}^{R} F_{ia} z_a , D_i \Big) \eqcomma
  \qquad
  p(z) = \prod_{a=1}^{R} \normal \big( z_a \big| 0, 1 \big) \eqperiod
  \label{eq:latent_likelihood}
\end{align}
The logarithm of the posterior $p(z|r) \propto p(r|z) \, p(z)$ is quadratic in $z_a$,
\begin{align}
  \log p(z|r) = - \frac{1}{2} \sum_{a,b=1}^{R} z_a \big( \Lambda^{-1} \big)_{ab} z_b + \sum_{a=1}^{R} z_a \sum_{i \in D_\text{train}} \frac{F_{ia} r_i}{D_i} + \text{const} \eqcomma
  \label{eq:latent_log_posterior}
\end{align}
so the posterior is a Gaussian with mean and covariance
\begin{align}
  \hat{z}_a = \sum_{b=1}^{R} \Lambda_{ab} \sum_{i \in D_\text{train}} \frac{F_{ib} r_i}{D_i} \eqcomma
  \qquad
  \big( \Lambda^{-1} \big)_{ab} = \delta_{ab} + \sum_{i \in D_\text{train}} \frac{F_{ia} F_{ib}}{D_i} \eqperiod
  \label{eq:latent_posterior}
\end{align}
Both sums run over all training points at once, without batches.
The matrix $\Lambda^{-1}$ is the matrix $M_{ab}$ of \cref{eq:capacitance}, evaluated on all training points instead of one batch, so again only an $R \times R$ matrix has to be inverted and the cost grows proportional to $N_\text{train} R^2$.
We evaluate \cref{eq:latent_posterior} once, using double precision.
This conditioning calculation treats the local training residuals as independent. 
Neglecting their correlations can underestimate the posterior uncertainty represented by $\Lambda$.

The shared latent vector allows the inferred collective correction to be evaluated at test points through the learned loading functions.
At previously unobserved inputs, the conditioned prediction and remaining covariance are
\begin{align}
  \ell'_\text{NN}(x) &= \ell_\text{NN}(x) + \sum_{a=1}^{R} F_a(x) \, \hat{z}_a \eqcomma \notag \\
  \Sigma'(x,x') &= \delta_{x x'} \, D(x) + \sum_{a,b=1}^{R} F_a(x) \, \Lambda_{ab} \, F_b(x') \eqperiod
  \label{eq:conditioned}
\end{align}
This is the posterior mean and covariance of Gaussian-process regression~\cite{Rasmussen:2006gp}, or regression kriging~\cite{Cressie:1993}, with the kernel
\begin{align}
  k(x,x') = \delta_{x x'} \, D(x) + \sum_{a=1}^{R} F_a(x) \, F_a(x') \eqcomma
  \label{eq:latent_kernel}
\end{align}
written in the latent space, which avoids the inversion of the $N_\text{train} \times N_\text{train}$ kernel matrix.
For the replicas, we write the remaining collective part with new factors,
\begin{align}
  F'_a(x) = \sum_{b=1}^{R} F_b(x) \, C_{ba}
  \qquad \text{with} \qquad
  \Lambda_{ab} = \sum_{c=1}^{R} C_{ac} C_{bc} \eqcomma
  \label{eq:conditioned_factors}
\end{align}
where $C_{ab}$ is the Cholesky factor of $\Lambda_{ab}$.
The marginal variance after conditioning,
\begin{align}
  \sigma^2(x) \to D(x) + \sum_{a=1}^{R} F'^2_a(x) \le \sigma^2(x) \eqcomma
  \label{eq:conditioned_width}
\end{align}
does not exceed the original variance within this fitted latent model, because conditioning reduces uncertainty in the collective coefficients and adds their inferred contribution to the central prediction.
For fixed loading functions, the correction is restricted to their $R$-dimensional span. 
This limits the flexibility of the analytic conditioning step, but does not prevent overfitting, since the loading functions were themselves learned from the same residuals.

Conditioning changes the central prediction and hence its residuals. 
The diagonal component $D(x)$ in \cref{eq:conditioned_width} was fitted before this correction and need not describe the remaining local error.
We train a new width network $\sigma_{\beta'}(x)$ with the loss of \cref{eq:sigma_head}, using the corrected residuals on the held-out training points,
\begin{align}
  r'_i = \ell_\text{true}(x_i) - \ell'_\text{NN}(x_i) \eqperiod
  \label{eq:corrected_residuals}
\end{align}
This new width, denoted by $\sigma'(x)$ from here on, is the uncertainty we quote for every point.
The weak remaining collective part $F'_a(x)$ is kept, and we can write the rest as
\begin{align}
  D'(x) = \sigma'^2(x) - \sum_{a=1}^{R} F'^2_a(x) \eqperiod
  \label{eq:refit_independent}
\end{align}
Where the collective variance exceeds $0.9\,\sigma'^2(x)$, we rescale all components of $F'_a(x)$ at that point by a common factor such that $\sum_a F'^2_a(x)=0.9\,\sigma'^2(x)$.
This keeps $D'(x)$ positive and the marginal variance at $\sigma'^2(x)$, but changes the covariance from the analytic conditioning at these points.
The adjusted factors enter the covariance model and the replicas without a second correlation fit.

The width networks of steps~2 and~3 have one output, $\log \sigma^2$.
Their last layer starts with zero weights and a bias equal to the logarithm of the mean squared residual, so training starts from a constant width that matches the residuals.
The correlation network has $1 + R$ outputs, a gate $h_\kappa(x)$ and raw loadings $\tilde{u}_{\kappa,a}(x)$, which give
\begin{align}
  \rho_\kappa(x) = \rho_\text{max} \, \text{sigmoid} \big( h_\kappa(x) + h_0 \big) \eqcomma
  \qquad
  u_{\kappa,a}(x) = \frac{\tilde{u}_{\kappa,a}(x)}{\big( \sum_b \tilde{u}_{\kappa,b}^2(x) \big)^{1/2}} \eqcomma
  \label{eq:corr_head_outputs}
\end{align}
with $\rho_\text{max} = 0.95$ and $h_0$ chosen such that $\rho_\kappa = 0.1$ at $h_\kappa = 0$.
The training settings of all networks are listed in Tab.~\ref{tab:training_settings}.

\subsection{Step 4: local correlations}
\label{sec:kernel}

The remaining error is also correlated between nearby points.
Following \cref{eq:two_scales}, we replace the independent part $\delta_{x x'} D'(x)$ of the remaining covariance by a kernel,
\begin{align}
  \Sigma'(x,x') = \sum_{a=1}^{R} F'_a(x) F'_a(x') + \sqrt{D'(x)} \, K(x,x') \sqrt{D'(x')} \eqperiod
  \label{eq:kernel_cov}
\end{align}
Here $F'_a(x)$ denotes the final factors, including any rescaling after the width refit.
The local kernel is introduced after conditioning and not included in the likelihood of \cref{eq:latent_likelihood}.
The complete covariance is therefore a staged approximation to the posterior of the joint local and collective model.
For the corrected residuals of \cref{eq:corrected_residuals}, this replaces the independent noise $\epsilon_i$ of \cref{eq:latent_model} by a random function of phase space,
\begin{align}
  r'(x) = \sum_{a=1}^{R} F'_a(x) \, z_a + \sqrt{D'(x)} \, g(x) \eqcomma
  \qquad
  z_a \sim \normal(0,1) \eqcomma
  \qquad
  \big\langle g(x) \, g(x') \big\rangle_g = K(x,x') \eqcomma
  \label{eq:kernel_model}
\end{align}
where $g(x)$ is a Gaussian process with zero mean and the kernel $K$~\cite{Rasmussen:2006gp}.
At any set of points $x_i$, the values $g(x_i)$ are jointly Gaussian with the covariance matrix $K(x_i,x_j)$, and $K(x,x) = 1$ keeps the variance $D'(x)$ at every point.

The kernel needs a distance in phase space.
The surrogate error depends on the event through its invariants, like the amplitude, and on the frame through the network inputs.
We number the particles $(\Pg,\Pg,\gamma,\gamma,\Pg)$ from 0 to 4 and use the invariants
\begin{align}
  \hat{s} = s_{01} = 2 p_0 \cdot p_1 \eqcomma
  \qquad
  s_{02} = 2 p_0 \cdot p_2 \eqcomma
  \qquad \ldots \eqcomma \qquad
  s_{34} = 2 p_3 \cdot p_4 \eqcomma
  \label{eq:invariants}
\end{align}
where $p_0$ and $p_1$ are the physical momenta of the incoming gluons, so that all invariants are positive.
The boost of the event is given by the rapidity of the initial state,
\begin{align}
  y_{01} = \frac{1}{2} \log \frac{E_0 + E_1 + p_{z,0} + p_{z,1}}{E_0 + E_1 - p_{z,0} - p_{z,1}} \eqperiod
  \label{eq:rapidity}
\end{align}
The 13 kernel coordinates are
\begin{align}
  u_1, \ldots, u_9 &= \log \frac{s_{02}}{\hat{s}}, \; \log \frac{s_{03}}{\hat{s}}, \; \log \frac{s_{04}}{\hat{s}}, \; \log \frac{s_{12}}{\hat{s}}, \; \log \frac{s_{13}}{\hat{s}}, \notag \\
  &\phantom{{}={}} \log \frac{s_{14}}{\hat{s}}, \; \log \frac{s_{23}}{\hat{s}}, \; \log \frac{s_{24}}{\hat{s}}, \; \log \frac{s_{34}}{\hat{s}} \eqcomma \notag \\
  u_{10}, \ldots, u_{13} &= \log \hat{s}, \; y_{01}, \; \cos \phi_2, \; \sin \phi_2 \eqcomma
  \label{eq:kernel_coordinates}
\end{align}
where $\phi_2$ is the azimuth of particle 2, the first photon in this numbering.
We standardise them with their means and standard deviations on the held-out training points.
The event shape $u_1, \ldots, u_9$, the scale $u_{10}$, the boost $u_{11}$, and the orientation $u_{12}, u_{13}$ then get separate correlation lengths.
We use a Gaussian RBF kernel with one correlation length per coordinate,
\begin{align}
  K(x,x') = \exp \left[ - \frac{1}{2} \sum_{k=1}^{13} \frac{\big( u_k(x) - u_k(x') \big)^2}{\xi_k^2} \right] \eqperiod
  \label{eq:kernel}
\end{align}
The kernel interpolates between independent and collective errors.
For two points separated by much more than $\xi_k$ in at least one coordinate, it approaches zero.
For $\xi_k \to 0$, the covariance matrix of $g$ at any set of distinct points therefore becomes the unit matrix,
\begin{align}
  K(x_i,x_j) \to \delta_{ij} \eqcomma
  \label{eq:kernel_limit}
\end{align}
and the values $g(x_i)$ become independent standard normal numbers.
\Cref{eq:kernel_model} then turns back into the latent model of \cref{eq:latent_model}, with $g(x_i) = \epsilon_i$.
Without a collective component, this gives independent Gaussian errors with the quoted marginal width.
For $\xi_k \to \infty$, the kernel becomes one, $g(x)$ is the same number everywhere, and the local part turns into one more collective direction $\sqrt{D'(x)}$.
Which limit an observable sees depends on how many of its points lie within a correlation length of each other, $n_\xi$ in \cref{eq:two_scales_sum}.
The lengths $\xi_k$ are the only parameters of this step.
We fit them on the pairs that each of up to $10^5$ random anchor points among the held-out training points forms with its 16 nearest neighbours, by Euclidean distance in the standardised coordinates.
For a pair $(i,j)$ the normalised residuals $t_i = r'_i / \sigma'_i$ and $t_j = r'_j / \sigma'_j$ are modelled by a bivariate normal distribution with correlation
\begin{align}
  \rho_{ij} = \frac{1}{\sigma'_i \sigma'_j} \left[ \sum_{a=1}^{R} F'_{ia} F'_{ja} + \sqrt{D'_i D'_j} \, K_{ij} \right] \eqperiod
  \label{eq:pair_correlation}
\end{align}
We minimise the mean negative log-likelihood over pairs. 
Since pairs share points, this is a pairwise composite-likelihood objective,
\begin{align}
  \loss_K(\xi) = \left\langle \frac{1}{2} \log \big( 1 - \rho_{ij}^2 \big) + \frac{t_i^2 - 2 \rho_{ij} t_i t_j + t_j^2}{2 \big( 1 - \rho_{ij}^2 \big)} \right\rangle_\text{pairs} \eqperiod
  \label{eq:pair_loss}
\end{align}
The normalised residuals are clipped at $\pm 4$, so that a few outliers do not dominate the fit, and the pair correlation is restricted to $[-0.999,0.999]$ for numerical stability.
We optimise the logarithms of the 13 lengths, starting from $\xi_k=0.5$, with 500 full-batch Adam updates at learning rate $0.05$ in double precision.

\subsection{Propagation to observables}
\label{sec:propagation}

We propagate the uncertainty with replicas, as in the Monte Carlo representation of parton-density uncertainties~\cite{Forte:2002fg,NNPDF:2021njg}.
Every replica is one possible surrogate, a function of phase space that can be evaluated at any point,
\begin{align}
  \ell^{(r)}(x) = \ell'_\text{NN}(x) + \sum_{a=1}^{R} F'_a(x) \, z^{(r)}_a + \sqrt{D'(x)} \, g^{(r)}(x) \eqcomma
  \qquad
  z^{(r)}_a \sim \normal(0,1) \eqcomma
  \label{eq:replicas}
\end{align}
with one latent vector and one draw $g^{(r)}(x)$ of the Gaussian process of \cref{eq:kernel_model} per replica.
We draw $g^{(r)}$ with random Fourier features~\cite{Rahimi:2007rff},
\begin{align}
  g^{(r)}(x) = \sum_{m=1}^{N_\psi} \psi_m(x) \, \nu^{(r)}_m \eqcomma
  \quad
  \psi_m(x) \propto \cos \bigg( \sum_{k=1}^{13} \frac{\omega_{mk} \, u_k(x)}{\xi_k} + b_m \bigg) \eqcomma
  \quad
  \nu^{(r)}_m \sim \normal(0,1) \eqcomma
  \label{eq:fourier_features}
\end{align}
with $N_\psi = 2000$ features, frequencies $\omega_{mk} \sim \normal(0,1)$, and phases $b_m$ drawn uniformly between $0$ and $2\pi$.
The features are drawn once and shared by all replicas, and only the weights $\nu^{(r)}_m$ change from replica to replica.
We normalise the features such that $\sum_m \psi_m^2(x) = 1$ at every point.
Then $g^{(r)}(x)$ has unit variance at every point, and its covariance between two points, $\sum_m \psi_m(x)\psi_m(x')$, approximates $K(x,x')$ with an error that decreases with the number of features.
For a surrogate without collective component and conditioning, with the width $\sigma_\beta(x)$ of step~2, the replicas reduce to
\begin{align}
  \ell^{(r)}(x) = \ell_\text{NN}(x) + \sigma_\beta(x) \, g^{(r)}(x) \eqperiod
  \label{eq:replicas_het}
\end{align}
The uncertainties as trained are propagated with their own $F_{ia}$ and $D_i$ and with independent noise at every point, and for an ensemble the replicas cycle through its members.
Every log-amplitude replica is mapped to amplitude space,
\begin{align}
  A^{(r)}(x) = \exp \left[ s_\text{train} \, \ell^{(r)}(x) + \mu_\text{train} \right] \eqcomma
  \label{eq:replica_amplitudes}
\end{align}
and the observable is evaluated on each transformed replica.
The replica distribution supplies its uncertainty intervals.
Since every replica is a surrogate of its own, normalised distributions and ratios follow in the same way as cross sections.
A bin of the hadronic cross section is
\begin{align}
  \sigma_\text{bin} = \frac{1}{\mathcal{S}} \int \d \zeta_1 \, \d \zeta_2 \; f_\Pg(\zeta_1) \, f_\Pg(\zeta_2) \int \d\Phi_3 \; \frac{A(x)}{2 \hat{s}} \; \Theta_\text{bin}(x) \eqcomma
  \label{eq:hadronic_xsec}
\end{align}
with the symmetry factor $\mathcal{S} = 2$ of the two photons, the momentum fractions $\zeta_{1,2}$ and densities $f_\Pg$ of the incoming gluons, the squared partonic energy $\hat{s} = \zeta_1 \zeta_2 s$ for the squared hadronic energy $s$, and the three-body phase space $\Phi_3$.
The phase-space point $x$ includes $\zeta_{1,2}$, and $\Theta_\text{bin}$ selects the bin.
Drawing $N$ points from a density $p(x)$ with respect to the integration measure above gives the Monte Carlo estimate
\begin{align}
  \sigma_\text{bin} \approx \sum_{i=1}^{N} c_i A(x_i)
  \qquad \text{with} \qquad
  c_i = \frac{1}{\mathcal{S} N} \, \frac{f_\Pg(\zeta_{1,i}) \, f_\Pg(\zeta_{2,i})}{2 \hat{s}_i \, p(x_i)} \; \Theta_\text{bin}(x_i) \eqperiod
  \label{eq:mc_weights}
\end{align}
The weights contain the parton densities, the flux and symmetry factors and the sampling density, but not the amplitude, so every bin is a linear observable.
In event generation with the surrogate, unweighted events follow the density
\begin{align}
  p(x) = \frac{1}{\mathcal{S} \, \sigma_\text{NN}} \, f_\Pg(\zeta_1) \, f_\Pg(\zeta_2) \, \frac{A_\text{NN}(x)}{2 \hat{s}} \eqcomma
  \label{eq:unweighted_density}
\end{align}
where $\sigma_\text{NN}$ is the fiducial cross section of the surrogate.
The parton densities, the flux factor and the symmetry factor then cancel in \cref{eq:mc_weights},
\begin{align}
  c_i = \frac{\sigma_\text{NN}}{N} \, \frac{\Theta_\text{bin}(x_i)}{A_\text{NN}(x_i)} \eqperiod
  \label{eq:unweighted_weights}
\end{align}
Every event carries the same weight.
The surrogate prediction in a bin follows from counting the events, and the true cross section from reweighting them,
\begin{align}
  \sum_{i=1}^{N} c_i A_\text{NN}(x_i) = \frac{\sigma_\text{NN}}{N} \sum_{i=1}^{N} \Theta_\text{bin}(x_i) \eqcomma
  \qquad
  \sum_{i=1}^{N} c_i A_\text{true}(x_i) = \frac{\sigma_\text{NN}}{N} \sum_{i=1}^{N} \Theta_\text{bin}(x_i) \, \frac{A_\text{true}(x_i)}{A_\text{NN}(x_i)} \eqperiod
  \label{eq:unweighted_bins}
\end{align}
Their difference is the error of the surrogate in this bin, including all parton densities and phase-space factors.
Dropping the constant prefactor gives the relative weights
\begin{align}
    c_i = \frac{1}{A_\text{NN}(x_i)} \eqperiod
  \label{eq:relative_weights}
\end{align}
They are fixed by the surrogate prediction and do not change between replicas.

\clearpage
\section{\texorpdfstring{Accuracy and calibration for $\mathrm{g}\mathrm{g}\to\gamma\gamma\mathrm{g}$}{Accuracy and calibration for gg -> γγg}}
\label{sec:results}

\begin{figure}[b!]
  \centering
  \includegraphics{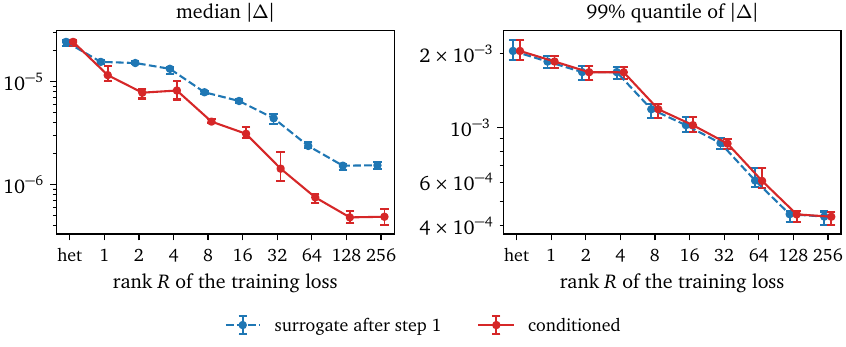}
  \caption{Median and $99\%$ quantile of the absolute relative prediction error $|\Delta|$ as a function of the rank of the correlated training loss, before and after conditioning. 
  The heteroscedastic baseline corresponds to $R=0$. 
  Both measures approach a plateau at $R=128$.}
  \label{fig:rank_scan_full}
\end{figure}

Figure~\ref{fig:rank_scan_full} shows the median and the $99\%$ quantile of the absolute relative error
\begin{align}
    |\Delta(x)| = \left|\frac{A_\text{true}(x) - A_\text{NN}(x)}{A_\text{true}(x)} \right|
\end{align}
as a function of the rank of the correlated loss.

In this setting, the heteroscedastic loss corresponds to $R=0$.
The rank scan shows the results after training the surrogate (step~1) and after conditioning on the training residuals.
The correlated loss improves the accuracy of the trained surrogate as the rank increases.
Averaged over five trainings, the median absolute relative error decreases from $2.4\cdot10^{-5}$ for the heteroscedastic baseline to $1.5\cdot10^{-6}$ at $R=128$, an improvement by a factor of 16. 
The $99\%$ quantile decreases from $2.1\cdot10^{-3}$ to $4.4\cdot10^{-4}$, a factor of 4.6.
Both measures approach a plateau at $R=128$, with little further improvement at $R=256$. 
We therefore use $R=128$ for the following comparisons against the heteroscedastic loss.

\begin{figure}[tbp]
  \centering
  \includegraphics{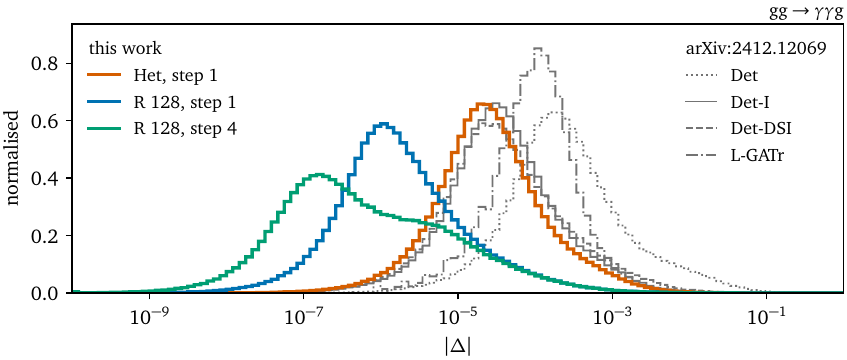}
  \caption{Accuracy of our surrogates compared with the single networks of Ref.~\cite{Bahl:2024gyt} on the same dataset.
  Det is an MLP, Det-I an MLP with the invariants as additional inputs like our networks, Det-DSI a deep-sets network with invariants, and L-GATr a Lorentz-equivariant transformer, all trained with a heteroscedastic loss.
  Our histograms pool the five trainings of the rank scan.
  All histograms are normalised to unit area.}
  \label{fig:previous}
\end{figure}

With conditioning, the median error at $R=128$ decreases further to $4.8\cdot10^{-7}$, a factor of 3.2 below the surrogate after step~1 and a factor of 51 below the heteroscedastic baseline.
The gain from conditioning grows with the rank, from a factor of 1.3 at $R=1$ to 3.2 for $R \geq 64$, while the heteroscedastic surrogate does not change at all.
This agrees with Sec.~\ref{sec:losses}, where the correlated loss leaves collective residual structure to the conditioning.
The $99\%$ quantile does not change with conditioning at any rank, and Fig.~\ref{fig:previous} shows that the bulk of the $|\Delta|$ distribution shifts to smaller values while its upper tail remains.

Figure~\ref{fig:previous} also shows the single networks of Ref.~\cite{Bahl:2024gyt}, trained on the same dataset with the same fractions of training, validation and test points.
Our heteroscedastic surrogate uses the inputs of their Det-I network and reaches a similar median $|\Delta|$, $2.4\cdot10^{-5}$ against $3.5\cdot10^{-5}$.
After all four steps, the rank-128 surrogate reaches $4.8\cdot10^{-7}$, a factor of 70 below their most accurate single networks, Det-I and Det-DSI, and a factor of 200 below their L-GATr.
Since our heteroscedastic surrogate, with the same network and training as the rank-128 surrogate, reaches the accuracy of Det-I, the additional gain comes from the correlated loss and the conditioning.

\begin{figure}[tbp]
    \centering
    \includegraphics[width=0.495\linewidth, page=1]{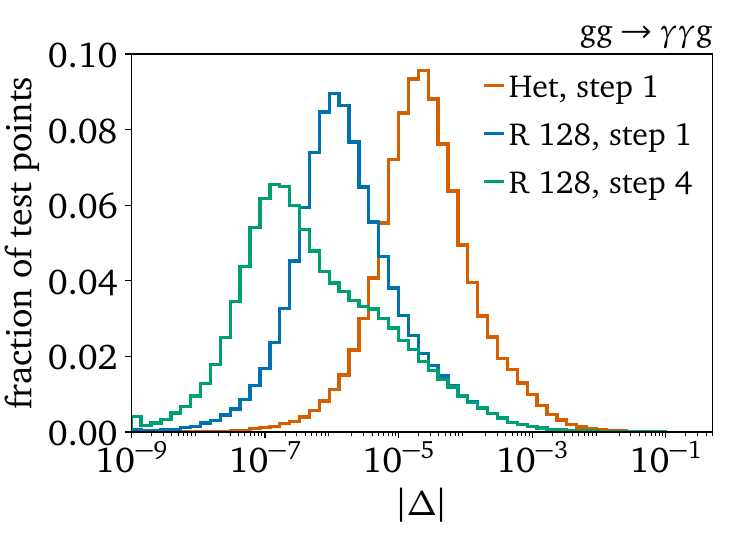}
    \includegraphics[width=0.495\linewidth]{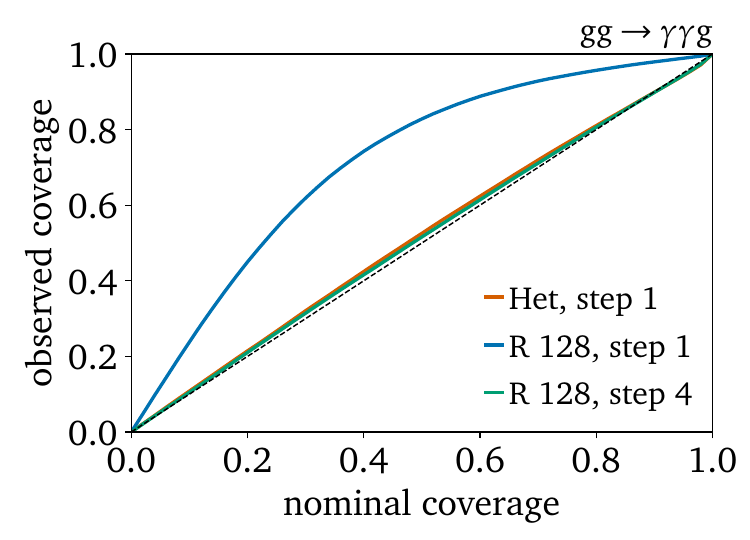}
    \includegraphics[width=0.495\linewidth, page=1]{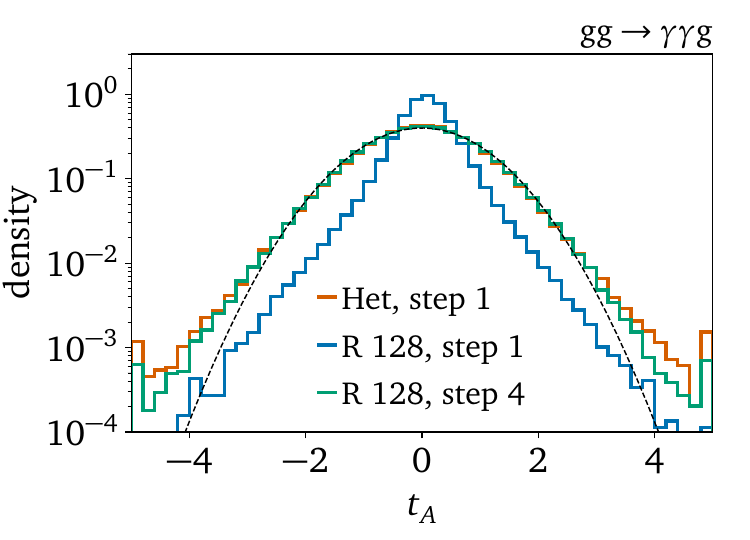}
    \includegraphics[width=0.495\linewidth, page=2]{figs/relative_uncertainty.pdf}
    \caption{Amplitude accuracy $|\Delta|$ (top left), pointwise coverage (top right), amplitude pulls $t_A$ (bottom left), and pointwise relative uncertainty (bottom right).
    All panels show one training. 
    We compare the heteroscedastic and rank-128 correlated surrogates, with their uncertainties as trained, against the rank-128 surrogate after all four steps.}
    \label{fig:acc_rank}
\end{figure}


The upper-right panel of Fig.~\ref{fig:acc_rank} compares the observed and nominal pointwise coverage.
The heteroscedastic surrogate with its uncertainty as trained follows the nominal coverage closely, while the rank-128 surrogate after step~1 overcovers substantially.
After all four steps, the pointwise coverage is nominal, with $69\%$ and $94.7\%$ of the test points at the $68\%$ and $95\%$ levels on average over the five trainings of the rank scan.
The quoted relative uncertainties in the lower-right panel follow the errors, with most points between $10^{-7}$ and $10^{-5}$ after all four steps, compared with $10^{-5}$ to $10^{-3}$ for the heteroscedastic surrogate.

The lower-left panel compares the amplitude pulls $t_A$ of \cref{eq:pulls} with a standard normal density, an approximate reference for the narrow log-normal distributions of Sec.~\ref{sec:log_space}.
The rank-128 surrogate after step~1 has narrow pulls, consistent with its overcoverage.
After all four steps, the pull distribution approaches that of the heteroscedastic surrogate, with deviations in the tails that become important for large sums in Sec.~\ref{sec:observable_calibration}.

\subsection{Kinematic distributions}
\label{sec:distributions}

\begin{figure}[t!]
  \centering
  \includegraphics[width=0.99\linewidth]{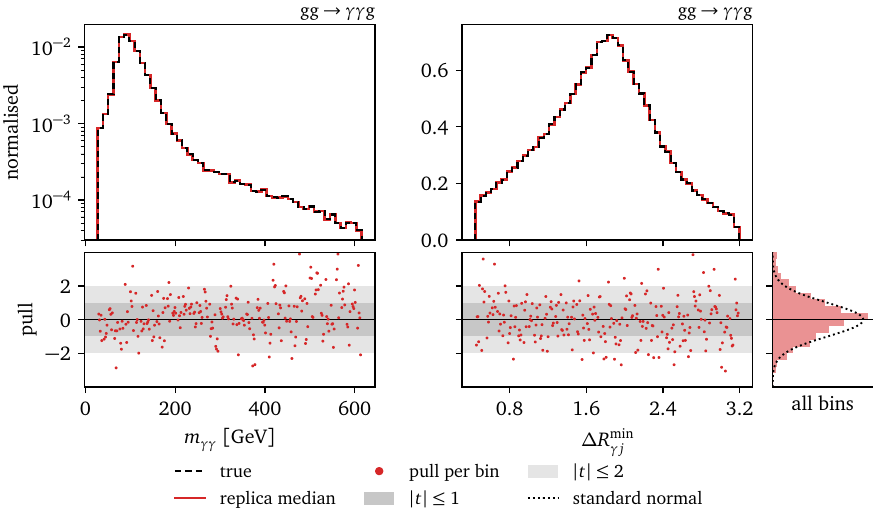}
  \caption{Normalised distributions of $m_{\gamma\gamma}$ (left) and $\Delta R_{\gamma j}^{\min}$ (right) for the rank-128 surrogate after all four steps.
  Upper panels compare the true distribution (black dashed) with the replica median (red) for the first training.
  Lower panels show bin pulls across independent trainings, with $|t|\leq 1$ and $|t|\leq 2$ shaded.
  The side histogram pools pulls from both observables and all trainings, compared with a standard normal density (black dotted).}
  \label{fig:distribution}
\end{figure}

Figure~\ref{fig:distribution} shows the normalised distributions of the diphoton invariant mass $m_{\gamma\gamma}$ and of the minimal photon-jet separation
\begin{align}
    \Delta R_{\gamma j}^{\min} = \min_{\gamma=\gamma_1,\gamma_2} \sqrt{(\eta_\gamma-\eta_j)^2+(\Delta\phi_{\gamma j})^2} \eqcomma
\end{align}
evaluated on 1000 replicas of the rank-128 surrogate after all four steps.
The bins use the relative weights of \cref{eq:relative_weights}, so the histograms show the distribution of the test points.
For the first training, the replica median agrees with the true distribution over the whole range, including the high-mass tail of $m_{\gamma\gamma}$ over several orders of magnitude.
The propagated uncertainty is orders of magnitude below the uncertainties from parton densities and scale variations.
The lower panels show one pull per bin and training, centred on the replica median and scaled by half the central $68.3\%$ replica interval for the reason given in Sec.~\ref{sec:log_space}.
Neighbouring bins of one training can show common structure, since their errors are correlated.
The side panel pools the pulls of both observables and all trainings, and their distribution is close to a standard normal.

\subsection{Correlation lengths}
\label{sec:lengths}

\begin{table}[t]
  \centering
  \small
  \begin{tabular}{l cc}
    \toprule
    coordinate & heteroscedastic & $R=128$ \\
    \midrule
    $\log (s_{04}/\hat{s})$ & $0.198 \pm 0.010$ & $0.157 \pm 0.004$ \\
    $\log (s_{14}/\hat{s})$ & $0.199 \pm 0.007$ & $0.162 \pm 0.001$ \\
    $\log (s_{24}/\hat{s})$ & $0.272 \pm 0.017$ & $0.187 \pm 0.016$ \\
    $\log (s_{34}/\hat{s})$ & $0.266 \pm 0.018$ & $0.184 \pm 0.009$ \\
    $\log (s_{02}/\hat{s})$ & $0.265 \pm 0.008$ & $0.189 \pm 0.011$ \\
    $\log (s_{03}/\hat{s})$ & $0.259 \pm 0.015$ & $0.189 \pm 0.014$ \\
    $\log (s_{12}/\hat{s})$ & $0.265 \pm 0.007$ & $0.184 \pm 0.011$ \\
    $\log (s_{13}/\hat{s})$ & $0.246 \pm 0.011$ & $0.183 \pm 0.007$ \\
    $\log (s_{23}/\hat{s})$ & $0.269 \pm 0.009$ & $0.274 \pm 0.024$ \\
    \midrule
    $\log \hat{s}$ & $0.226 \pm 0.003$ & $0.220 \pm 0.006$ \\
    $y_{01}$ & $0.544 \pm 0.022$ & $1.214 \pm 0.132$ \\
    $\cos \phi_2$ & $4.20 \pm 0.37$ & $2.54 \pm 0.28$ \\
    $\sin \phi_2$ & $4.24 \pm 0.21$ & $2.72 \pm 0.17$ \\
    \bottomrule
  \end{tabular}
  \caption{Correlation lengths of the local kernel in the unstandardised coordinates of \cref{eq:kernel_coordinates}, that is $\xi_k$ times the standard deviation of $u_k$. 
  Mean and standard deviation over five trainings. 
  The particles $(\Pg,\Pg,\gamma,\gamma,\Pg)$ are numbered from 0 to 4.}
  \label{tab:lengths}
\end{table}

Table~\ref{tab:lengths} lists the correlation lengths of the local kernel of \cref{eq:kernel} for the heteroscedastic and the rank-128 surrogate.
The lengths vary between trainings by at most about ten per cent, so they characterise the amplitude and the network.
\Cref{eq:kernel} has the same form in the unstandardised coordinates, with the lengths of Tab.~\ref{tab:lengths}.
In the numbering of \cref{eq:kernel_coordinates}, $\xi_{10}$, $\xi_{11}$, $\xi_{12}$ and $\xi_{13}$ are the lengths of $\log \hat{s}$, $y_{01}$, $\cos \phi_2$ and $\sin \phi_2$.
For two points that differ only in the coordinate $u_k$, the kernel reduces to
\begin{align}
  K_{ij} = \exp \left[ - \frac{\big( u_k(x_i) - u_k(x_j) \big)^2}{2 \xi_k^2} \right] \eqperiod
  \label{eq:kernel_one}
\end{align}
Neglecting the small remaining collective part, the normalised residuals $t_i$ of \cref{eq:pair_correlation} follow the Gaussian process $g$ of \cref{eq:kernel_model}, with unit variance and the correlation $K_{ij}$.
The difference of the normalised residuals at two points then has the variance
\begin{align}
  \big\langle (t_i - t_j)^2 \big\rangle_g
  = \big\langle t_i^2 \big\rangle_g + \big\langle t_j^2 \big\rangle_g - 2 \big\langle t_i t_j \big\rangle_g
  = 2 \big( 1 - K_{ij} \big) \eqperiod
  \label{eq:error_change}
\end{align}
For similar uncertainties at the two points, the error therefore changes between them by $\sqrt{2(1-K_{ij})}$ in units of $\sigma'$, and by more than $\sigma'$ once $K_{ij} < 1/2$.
According to \cref{eq:kernel_one}, this happens for points that differ only in $u_k$ by more than
\begin{align}
  \big| u_k(x_i) - u_k(x_j) \big| = \sqrt{2 \ln 2} \; \xi_k \approx 1.18 \, \xi_k \eqcomma
  \label{eq:sigma_separation}
\end{align}
so a short length means that the error changes quickly along $u_k$, compared with the uncertainty $\sigma'$ of the respective surrogate.

The amplitude does not depend on the orientation of the event about the beam axis or on its boost along it.
Along these directions $\ell_\text{true}$ does not change, so the change of the error is the change of the prediction.
We call a symmetry learned if no transformation within the range of the data changes the prediction by more than $\sigma'$, that is if $K_{ij} > 1/2$ for the most distant points related by the transformation.
According to \cref{eq:sigma_separation}, this requires lengths larger than the largest change of the respective coordinates within the data, divided by $1.18$.
A rotation about the beam axis changes only $\cos \phi_2$ and $\sin \phi_2$, and the most distant points have opposite azimuths, between which the two coordinates change by $-2 \cos \phi_2$ and $-2 \sin \phi_2$.
\Cref{eq:kernel} then gives
\begin{align}
  K_{ij} = \exp \left[ - 2 \left( \frac{\cos^2 \phi_2}{\xi_{12}^2} + \frac{\sin^2 \phi_2}{\xi_{13}^2} \right) \right]
  \geq \exp \left[ - \frac{2}{\min \big( \xi_{12}, \xi_{13} \big)^2} \right] \eqcomma
  \label{eq:kernel_azimuth}
\end{align}
where $\phi_2$ is the azimuth at $x_i$.
For both surrogates $\xi_{12}$ is the shorter of the two lengths, and with $\xi_{12} = 2.54$ for the rank-128 and $4.20$ for the heteroscedastic surrogate the bound is $e^{-2/2.54^2} = 0.73$ and $e^{-2/4.20^2} = 0.89$.
A rotation therefore changes the prediction by at most $\sqrt{2(1-0.73)} = 0.73$ and $\sqrt{2(1-0.89)} = 0.47$ in units of $\sigma'$.
The bound exceeds $1/2$ as long as $\xi_{12}$ and $\xi_{13}$ exceed $2/1.18 = 1.7$, which holds for both surrogates, so the network has learned the azimuthal symmetry.

A boost along the beam axis changes only $y_{01}$, and \cref{eq:kernel_one} with $u_{11} = y_{01}$ gives
\begin{align}
  K_{ij} = \exp \left[ - \frac{\big( y_{01}(x_i) - y_{01}(x_j) \big)^2}{2 \xi_{11}^2} \right]
  \geq \exp \left[ - \frac{\big( y_{01}^\text{max} - y_{01}^\text{min} \big)^2}{2 \xi_{11}^2} \right] \eqcomma
  \label{eq:kernel_boost}
\end{align}
where $y_{01}^\text{max}$ and $y_{01}^\text{min}$ are the largest and the smallest value of $y_{01}$ in the data.
The data extend over $|y_{01}| \lesssim 2.3$, a range of $4.6$.
The bound is then $e^{-4.6^2/(2 \cdot 1.214^2)} = e^{-7.2}$ for the rank-128 and $e^{-4.6^2/(2 \cdot 0.544^2)} = e^{-36}$ for the heteroscedastic surrogate, so the errors at the most distant points are uncorrelated and the prediction changes between them by $\sqrt{2}$ in units of $\sigma'$.
According to \cref{eq:sigma_separation}, it changes by $\sigma'$ already for a boost by $1.18 \cdot 1.214 = 1.43$ and $1.18 \cdot 0.544 = 0.64$ units of rapidity.
The bound exceeds $1/2$ only for $\xi_{11} > 4.6/1.18 = 3.9$, three and seven times the lengths in Tab.~\ref{tab:lengths}, so the network has not learned the boost symmetry, even though the invariants among its inputs respect it.

Without an internal mass scale and with fixed couplings, the amplitude also scales exactly like $1/\hat{s}$ at fixed ratios of the invariants.
Scaling all momenta changes only $\log \hat{s}$ among the coordinates and shifts $\ell_\text{true}$ by the same amount everywhere, so for a network with this exact scaling the error would not change along $\log \hat{s}$.
\Cref{eq:kernel_one} with $u_{10} = \log \hat{s}$ gives
\begin{align}
  K_{ij} = \exp \left[ - \frac{\big( \log \hat{s}(x_i) - \log \hat{s}(x_j) \big)^2}{2 \xi_{10}^2} \right]
  \geq \exp \left[ - \frac{\big( \log \hat{s}^\text{max} - \log \hat{s}^\text{min} \big)^2}{2 \xi_{10}^2} \right] \eqcomma
  \label{eq:kernel_scaling}
\end{align}
where $\hat{s}^\text{max}$ and $\hat{s}^\text{min}$ are the largest and the smallest value of $\hat{s}$ in the data.
In the data $\sqrt{\hat{s}}$ ranges from 93~GeV to 1~TeV, a range of $2 \log (1000/93) = 4.75$ in $\log \hat{s}$.
The bound is then $e^{-4.75^2/(2 \cdot 0.220^2)} = e^{-233}$ for the rank-128 and $e^{-4.75^2/(2 \cdot 0.226^2)} = e^{-221}$ for the heteroscedastic surrogate, so the errors at the most distant points are again uncorrelated.
According to \cref{eq:sigma_separation}, the prediction deviates from the exact scaling by $\sigma'$ already when $\log \hat{s}$ changes by $1.18 \cdot 0.220 = 0.26$ and $1.18 \cdot 0.226 = 0.27$, that is when $\hat{s}$ changes by about $30\%$.
The bound exceeds $1/2$ only for $\xi_{10} > 4.75/1.18 = 4.0$, about 18 times the lengths in Tab.~\ref{tab:lengths}, so the network does not represent this scaling.
The lengths along the event shape, also logarithms of invariants, are similar, so the network learns the dependence on $\hat{s}$ like that on any other variable.

All these changes are relative to $\sigma'$, which is about 50 times smaller for the rank-128 surrogate, like its median error.
In absolute terms, the rank-128 surrogate therefore deviates from both symmetries and from the scaling far less, also along the azimuth, where its lengths are shorter.

Along the event shape, the amplitude itself changes, and the lengths only show how fast the error changes.
The rank-128 surrogate has shorter lengths than the heteroscedastic one, except for the squared diphoton mass $s_{23} = m_{\gamma\gamma}^2$, so its error changes on finer scales.
For both surrogates, the shortest lengths belong to $s_{04}$ and $s_{14}$, which vanish when the final-state gluon becomes collinear to an incoming gluon.

With these lengths, a typical test point of the rank-128 surrogate has $n_\xi \approx 15$ other test points within a correlation length, as defined in \cref{eq:two_scales_sum}.
The variance of large sums, however, comes from the points with the largest widths, which lie in sparse regions and have almost no such neighbours.
Weighted with the independent variances $D'(x)$, the kernel raises the variance of the sum over all test points by only $0.3\%$.
Since $n_\xi$ grows linearly with the number of points, this increase becomes of order one for a sample of $10^8$ events with the same distribution.

\subsection{Coverage of observables}
\label{sec:observable_calibration}

\begin{figure}[b!]
    \centering
    \includegraphics[width=0.495\linewidth, page=1]{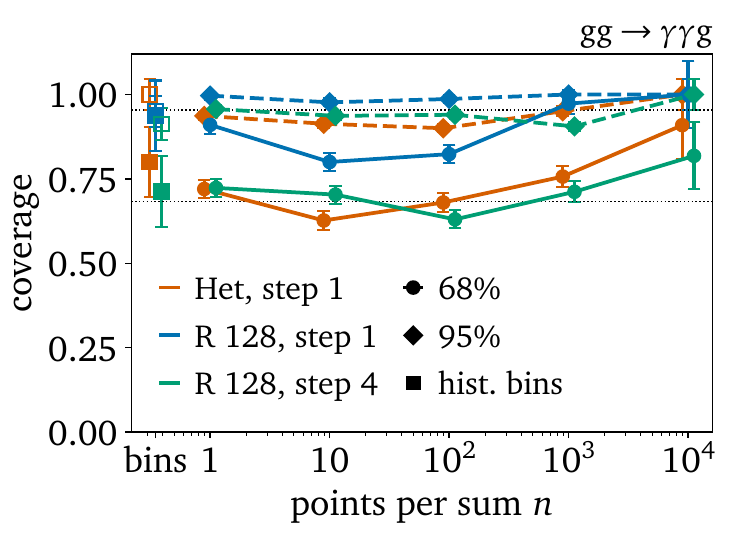} 
    \includegraphics[width=0.495\linewidth, page=2]{figs/observables.pdf} 
    \caption{Coverage of histogram bins and sums of $n$ points with the relative (left) and flat (right) weights.
    The error bars show the binomial scatter of \cref{eq:binomial_error} for a calibrated model.
    Both panels show one training. 
    We compare the heteroscedastic and rank-128 correlated surrogates, with their uncertainties as trained, against the rank-128 surrogate after all four steps.}
    \label{fig:observables}
\end{figure}

Figure~\ref{fig:observables} tests the propagation to histogram bins and to sums of $n$ test points, with the relative weights of \cref{eq:relative_weights} in the left panel and flat weights in the right panel.
Numerically, we use $c_i = 1/A_0(x_i)$ with the median $A_0$ of Sec.~\ref{sec:log_space}, which differs from $1/A_\text{NN}(x_i)$ by relative corrections of order $w^2$.
Since the weights are the same for all replicas, the replica sums and the true sum have the same expectation under the fitted log-normal model, $n$ for the weights $1/A_\text{NN}$ and $\sum_i e^{w_i^2/2}$ for the weights $1/A_0$.
Weights $1/A_\text{true}$ would centre the replica sums at
\begin{align}
\left\langle \sum_i \frac{A_\text{NN}(x_i)}{A_\text{true}(x_i)} \right\rangle_{t_\ell} \approx n \left( 1 + \big\langle w^2 \big\rangle_\text{sum} \right) \eqcomma
\end{align}
for standard normal pulls $t_\ell$, while the true sum stays at $n$, a shift that need not be negligible for large sums.
With the relative weights, every sum has the form of a bin of events unweighted with the surrogate, \cref{eq:unweighted_bins}.
Since the coverage test does not require the test points to follow the density of \cref{eq:unweighted_density}, we use them as they are.

Each histogram bin is itself a sum, of about $1.1\cdot10^4$ test points that are neighbours in the binned observable. 
We use 20 equal-population bins in each of the leading- and subleading-photon transverse momenta, the diphoton invariant mass, and the jet transverse momentum, resulting in 80 bins in total.
For each $n = 1, 10, \ldots, 10^4$, we partition the test points randomly into disjoint subsets of $n$ points and evaluate up to 300 of them, which gives 222 sums at $n=10^3$ and 22 at $n=10^4$.
For every bin and sum, we check whether the central quantile interval of 1000 replicas contains the value from the exact amplitudes.
If the uncertainties are calibrated and $m$ tests at the nominal level $l$ are independent, the observed coverage scatters binomially with the standard deviation
\begin{align}
  \Delta l = \sqrt{\frac{l (1-l)}{m}} \eqcomma
  \label{eq:binomial_error}
\end{align}
which we show as error bars.
For the bins we use $m=20$, the number of bins of one observable, because bins of different observables share points.
The error bars treat the tests of one training as independent, although they share its error function, as discussed in Sec.~\ref{sec:correlations}.
The scatter between independent trainings shows whether this matters.

Figure~\ref{fig:observables} shows one training with the same setup as the five trainings of the rank scan.
The rank-128 surrogate as trained overcovers at both levels, consistent with its conservative pointwise uncertainties.
For the complete method, the $68\%$ coverage of the bins and of the sums of up to $10^3$ points lies between $63\%$ and $72\%$, within about two error bars of the nominal value.
At the $95\%$ level, the bins and the sums of up to $10^2$ points are close to nominal, while the sums of $10^3$ points cover only $90.5\%$, more than three error bars below it.
The heteroscedastic surrogate with its uncertainty as trained deviates at least as much, with $90\%$ to $91\%$ at the $95\%$ level for $n=10$ and $10^2$.
At $n=10^4$, the 22 sums give error bars of $0.10$ at $68\%$ and $0.05$ at $95\%$, so this size is a weak test.
Over the five trainings of the rank scan, the $68\%$ coverage of the complete method agrees with the nominal value up to $n=10^3$, and the scatter between the trainings matches the binomial error bars.
At the $95\%$ level, the sums of $10^2$ and $10^3$ points cover $91.5\%$ and $91.8\%$ on average and fall below the nominal value in every training, so the deficit is systematic.

The deficit comes from the distribution of the uncertainties over phase space.
The variance of a linear observable is dominated by the points with the largest contributions, which we count with the effective number of points
\begin{align}
  n_\text{eff} = \frac{\left( \sum_i v_i \right)^2}{\sum_i v_i^2} \eqcomma
  \qquad
  v_i = c_i^2 \, \text{Var}(A_i) \eqperiod
  \label{eq:n_eff}
\end{align}
For random sums of $10^3$ and $10^4$ points, the median $n_\text{eff}$ is 2.3 over the five trainings and between 1.9 and 3.0 in each of them, so each sum is effectively set by two or three points.
With the relative weights, these are the points with the largest width $\sigma_\ell$, which lie in sparse regions of phase space.
Their errors have heavier tails than the bulk.
For the $1\%$ of test points with the largest width, the $95\%$ intervals cover $90\%$ to $94\%$, and $1.3\%$ to $3.9\%$ of the pulls exceed 3 in absolute value, compared with $0.6\%$ to $0.7\%$ in the bulk and $0.27\%$ for a Gaussian.
Part of these errors is shared between trainings.
The correlation between the pulls of independent trainings grows from $0.05$ in the bulk to $0.28$ for the $0.1\%$ of points with the largest width.

Neither a different width model nor averaging removes the deficit.
Stiffer width refits in step~3, with a smaller network, fewer epochs, or weight decay, remove the overfitting of the most uncertain held-out points but raise the $95\%$ coverage of large sums by at most $0.02$, within the error bars.
Averaging five independent trainings and rescaling the width to the training residuals of the mean calibrates the bulk, but not the most uncertain points, whose shared errors do not average out.
Nor does the correlated part of the replicas cause it, since replicas with independent errors of the same widths give the same coverage for all bins and random sums as the complete model, with or without the local kernel.
After conditioning, the remaining collective error is too small to matter for these observables, and the local kernel has little effect, because the most uncertain points have almost no neighbours within a correlation length, as shown in Sec.~\ref{sec:lengths}.
The $95\%$ intervals of large sums therefore remain slightly optimistic, a limitation set by the tails of the most uncertain points.

\begin{figure}[t]
  \centering
  \includegraphics{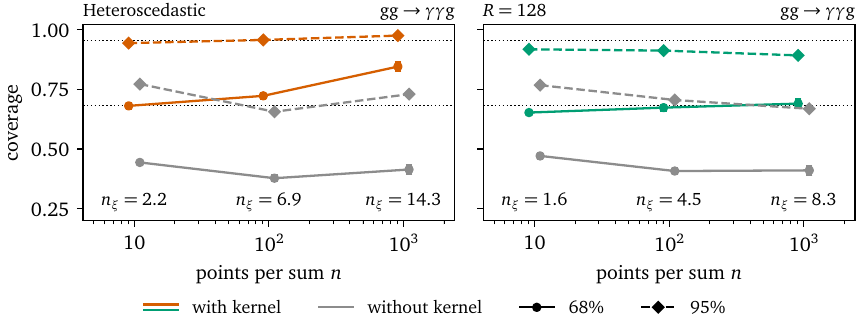}
  \caption{Coverage of sums over the $n$ nearest neighbours of random test points with the relative weights, for the heteroscedastic (left) and rank-128 (right) surrogates after all four steps, pooled over five trainings.
  The coloured points use the replicas with the kernel, the grey points replicas that keep the collective part but treat the remaining error as independent.
  The error bars show the scatter of \cref{eq:binomial_error} for a calibrated model and the sums of all five trainings, which is at most $0.02$ and thus mostly hidden by the markers.
  $n_\xi$ is the median over the sums of the mean number of other points of the sum within a correlation length, \cref{eq:two_scales_sum}.}
  \label{fig:neighbours}
\end{figure}

Random sums and histogram bins hardly test the local correlations, because their variance comes from isolated points.
Sums over the $n$ nearest neighbours of a random test point, by distance in the kernel coordinates scaled with the fitted lengths, contain many points within a correlation length by construction.
For $n = 10$, 100 and $10^3$, we form up to 300 such disjoint sums from at most half of the test points.
Figure~\ref{fig:neighbours} compares their coverage for the complete method with replicas that keep the collective part but treat the remaining error as independent.
Without the kernel, the $68\%$ intervals cover only $38\%$ to $47\%$ of the sums and the $95\%$ intervals $66\%$ to $77\%$, for both surrogates.
With the kernel, the rank-128 surrogate covers $65\%$ to $69\%$ and $89\%$ to $92\%$, close to nominal at the $68\%$ level and one to two percentage points below the random sums of the same size at the $95\%$ level.
For the heteroscedastic surrogate, the kernel overcovers the largest neighbourhoods, with $85\%$ at the $68\%$ level for $n = 10^3$, so its fitted lengths overestimate the correlations over larger distances.
Independent pointwise uncertainties therefore underestimate the uncertainty of observables that collect neighbouring points, and the kernel of the rank-128 surrogate describes these correlations.

\section{Conclusion}
\label{sec:conclusion}

We have propagated the error of neural amplitude surrogates from single phase-space points to the observables computed from the generated events.
For exact training amplitudes, the width learned by a heteroscedastic loss describes the full approximation error of its own network, so adding the member spread of an ensemble counts the fluctuation between trainings twice.
Like the amplitude and the surrogate, the approximation error is a smooth function of phase space, so it does not average out in histogram bins, cross sections or unbinned likelihoods, and its correlations between points enter every observable.

Our method separates the prediction from its uncertainty.
A surrogate trained with any loss is kept fixed, and three further steps learn its error from its own residuals.
A width network gives the size of the error, and a low-rank correlation network gives the shape of its collective part.
Conditioning this collective part on the training residuals turns it into a correction of the prediction, after which the remaining width is refitted on held-out training points and a kernel in physical phase-space coordinates describes the local correlations.
Replicas drawn from this model are smooth functions of phase space, and every observable evaluated on them carries the modelled correlations.

For the loop-induced $\Pg\Pg \to \gamma\gamma\Pg$ amplitudes, the correlated training loss reduces the median relative error of the surrogate by more than an order of magnitude compared with the heteroscedastic loss, with a plateau around rank $R=128$.
Conditioning reduces it by another factor of about three, while the $99\%$ quantile of the error stays almost unchanged.
On the same dataset, the surrogate after all four steps is a factor of 70 more accurate than the most accurate single networks of Ref.~\cite{Bahl:2024gyt} and a factor of 200 more accurate than its L-GATr.

After all four steps the pointwise uncertainties are calibrated, whereas the correlated surrogate with its uncertainties as trained overcovers.
Histogram bins and sums of up to $10^3$ points reach nominal coverage at the $68\%$ level, with a scatter between trainings as expected from binomial statistics.
At the $95\%$ level, sums of $10^2$ to $10^3$ points cover about $92\%$.
Such sums are dominated by a few points with the largest uncertainties, whose errors have heavier tails than the Gaussian model and are partly shared between independent trainings.

After conditioning, the remaining collective error is small enough that independent pointwise uncertainties with the same widths give the same coverage for histogram bins and random sums.
The local correlations do not change this either, because the most uncertain points, which dominate these sums, have almost no neighbours within a correlation length.
Sums over neighbouring test points isolate the local correlations.
With independent errors, the $68\%$ intervals cover fewer than half of such sums, while the kernel restores $65\%$ to $69\%$ for the rank-128 surrogate.
The fitted correlation lengths also show that the network has learned the azimuthal symmetry, since its error changes by less than its uncertainty over the full range of the azimuth.
The error changes by its uncertainty already under boosts by 1.4 units of rapidity, a third of the range of the data, and under changes of $\hat{s}$ by $30\%$ at fixed event shape, so the network has learned neither the boost symmetry nor the exact $1/\hat{s}$ scaling of the amplitude.

Since all observables of one surrogate share the same error function, validating correlated uncertainties requires several independent trainings.
A natural next step is to fit a Student-$t$ likelihood to the residuals of the trained surrogate~\cite{Bahl:2026qaf}.
Its degrees of freedom control the tail weight and could vary across phase space. 
We would test whether a correlated extension improves the $95\%$ coverage of large sums while preserving the calibration of the central intervals. 
Denser event samples and unbinned likelihoods would provide further tests of the local correlations.
Building the boost symmetry and the $1/\hat{s}$ scaling into the network would remove two directions of its error.

\section*{Code and data availability}
The code for this paper is available at \url{https://github.com/NinaElmer/cocoa}.
The repository also describes how to obtain the $\Pg\Pg\to\gamma\gamma\Pg$ dataset of Sec.~\ref{sec:dataset}, in the order that defines the training, validation and test split.

\section*{Acknowledgements}

We would like to thank Henning Bahl for his contributions in the early stages of this project.
NE is funded by the Infosys-Cambridge AI Centre.
Computing resources were provided by the CINECA Leonardo HPC cluster through the INFN grant PML4HEP.

\clearpage
\appendix
\section{Training and replica settings}

\label{app:training}

The training and replica settings are summarised in
Tab.~\ref{tab:training_settings}.

\begin{table}[H]
    \centering
    \begin{tabular}{l|c}
        \toprule
        Parameter & Value \\
        \midrule
        Hidden layers (surrogate / uncertainty networks) & $5$ / $4$ \\
        Hidden units and activation & 128, GELU \\
        Training epochs (surrogate / uncertainty networks) & $6250$ / $300$ \\
        Batch size & 1024 \\
        Optimiser and scheduler & AdamW, one cycle \\
        Maximum learning rate & $2.5\cdot10^{-4}$ \\
        Position of the maximum & $30\%$ of the updates \\
        Weight decay and gradient clipping & 0, unit norm \\
        Precision & double \\
        Correlation-network rank and restarts & 128, three fits \\
        \midrule
        Maximum kernel anchors and neighbours per anchor & $10^5$, 16 \\
        Normalised residual clipping & $[-4,4]$ \\
        Kernel optimisation & 500 Adam steps at $0.05$ \\
        Random Fourier features & 2000 \\
        \bottomrule
    \end{tabular}
    \caption{Training and replica settings. 
    The data are split in file order into training, test, and validation blocks. 
    Every network keeps the weights with the lowest validation loss.}
    \label{tab:training_settings}
\end{table}

For the correlated loss, the training of the surrogate multiplies the predicted $\rho_\theta(x)$ by a factor that is zero for the first 375 epochs and rises linearly to one over the following 375 epochs.
The validation loss always uses the full predicted covariance.

\clearpage
\bibliography{refs}
\end{document}